\documentclass[10pt,aps,prd,twocolumn,superscriptaddress,nofootinbib,floatfix,amsmath,amssymb,colorlinks=true,linkcolor=blue,citecolor=blue,urlcolor=blue]{revtex4-2}
\usepackage{graphicx}
\usepackage{bm}
\usepackage{dcolumn}
\usepackage[colorlinks=true,linkcolor=blue,citecolor=blue,urlcolor=blue]{hyperref}
\usepackage{orcidlink}
\usepackage{soul}
\usepackage{xcolor}

\newcommand{\et}{\tilde\epsilon}
\newcommand{\pt}{\tilde p}
\newcommand{\nt}{\tilde n}
\newcommand{\Nt}{\tilde N}
\newcommand{\ct}{\tilde c_s}
\newcommand{\Gt}{\tilde\Gamma}
\newcommand{\Msun}{M_\odot}
\newcommand{\NM}{\mathrm{NM}}
\newcommand{\DM}{\mathrm{DM}}
\newcommand{\fdm}{f_{\mathrm{DM}}}
\newcommand{\cmerg}{\mathrm{cm^3\,erg^{-1}}}

\newcommand{\rev}{\color{blue}}

\begin{document}

\title{Radial stability and oscillation spectrum of dark-matter admixed neutron stars
in energy-momentum squared gravity}

\author{A. C.  Khunt\,\orcidlink{0000-0002-5615-4645}}
\email{ack.gravity@gmail.com}
\affiliation{Department of Physics, Sardar Patel University, Vallabh Vidyanagar 388120, Gujarat, India}
\author{Chiranjeeb Singha\,\orcidlink{0000-0000-0000-0000}}
\email{chiranjeeb.singha@gmail.com}
\affiliation{School of Physical Sciences, Indian Association for the Cultivation of Science, 2A Raja S.C. Mullick Road, Kolkata 700032, India}

\date{\today}

\begin{abstract}
We study neutron stars containing self-interacting fermionic dark matter in energy-momentum squared gravity (EMSG), with the action term $\alpha T_{\mu\nu}T^{\mu\nu}$. Dark matter and a departure from general relativity (GR) change the same observables and must be studied together. If nuclear and dark matter interact only gravitationally and each couples to this term through its own energy-momentum tensor, the star is exactly a two-fluid star in GR made of effective fluids. This yields the equilibrium, tidal and radial pulsation equations and shows that stability is set by effective, not physical, particle numbers. Using the BSk22 equation of state and a 1 GeV fermion, we compute masses, radii, tidal deformabilities, radial modes and the stability boundary for dark-matter fractions $f_{\rm DM}\le10\%$ and $-1\le\alpha\le5$ ($\alpha$ in $10^{-38}$ cm$^3$ erg$^{-1}$). For $\alpha=5$, a $1.4M_\odot$ star becomes 1.3-1.5 km larger and about 50\% more deformable, and the maximum mass drops by $0.08M_\odot$. Dark matter shrinks the star; in the radius, $f_{\rm DM}$ is compensated by $\alpha\simeq0.35(f_{\rm DM}/1\%)$. Tidal deformability, maximum mass and radial modes break this degeneracy: the fundamental mode carried by nuclear matter falls by 13-16\%, that carried by dark matter by only 6-8\%. With 10\% dark matter, a $2M_\odot$ star requires $\alpha\lesssim0.2$. A positive $\alpha$ softens the inner core and reduces the dark matter a stable star can hold: a $2M_\odot$ star collapses after capturing $0.10M_\odot$ for $\alpha=5$, against $0.15M_\odot$ in GR. A Bayesian analysis of NICER, GW170817 and radio-pulsar data, with the causality condition $\alpha\gtrsim-0.3$, gives $\alpha<2.7$ (95\%) and $f_{\rm DM}=5.8^{+3.3}_{-4.2}\%$; the data do not favour EMSG over GR, and the mild preference for dark matter reflects the stiffness of BSk22 rather than a detection.
\end{abstract}

\maketitle

% ==========================================================================================
\section{Introduction}
\label{sec:intro}
% ==========================================================================================
Neutron stars reach central densities several times nuclear saturation and surface compactnesses $GM/Rc^2\sim0.2$.
No other stable object combines such dense matter with such strong gravity, which makes neutron stars natural
laboratories for two open problems: the nature of dark matter (DM) and the behaviour of gravity inside matter. The
observational situation has also changed in the last decade. Radio timing has established pulsars of about
$2\,M_\odot$ \cite{Antoniadis2013,Fonseca2021}, the gravitational-wave event GW170817 bounded the tidal
deformability of a $1.4\,M_\odot$ star \cite{GW170817,Abbott2019PRX}, and pulse-profile modelling with the Neutron Star
Interior Composition Explorer (NICER) has measured radii of several pulsars at the 5--10\% level
\cite{Riley2019,Miller2021,Salmi2024,Vinciguerra2024,Choudhury2024}. Any modification of the stellar interior,
whether from new particles or new gravity, now has to be tested against these data.

DM can be captured from the galactic halo, produced in the progenitor or the newly born star, or
generated by neutron decay into dark particles \cite{Goldman1989,Kouvaris2008,Bertone2008,Nelson2019}. If it does
not annihilate, a dark component of a few percent of the stellar mass can build up, forming a DM-admixed
neutron star (DANS); see Ref.~\cite{Grippa2025review} for a recent review. Most work treats nuclear matter (NM) and DM as
fluids that interact only through gravity, each with its own equation of state (EoS) and conserved particle number
\cite{Sandin2009,Leung2011,Leung2012,Ellis2018,Das2022}. Depending on the DM particle mass and self-interaction,
the dark component forms a compact core, which lowers the maximum mass, radius and tidal deformability, or an
extended halo, which increases them \cite{Ellis2018,Kain2021a,Grippa2026}. Recent studies use realistic nuclear
equations of state \cite{Scordino2024}, study the radial \cite{Leung2012,Kain2021b,Routaray2023} and nonradial
\cite{Shirke2024,Sotani2025} oscillation spectra, and consider direct dark--nuclear couplings
\cite{Hajkarim2024}. Bayesian analyses of NICER and gravitational-wave data now place joint bounds on the DM
particle properties and the dark mass fraction
\cite{Thakur2024,Arvikar2025,Karkevandi2026}. A common finding is that DM fractions of a few percent remain
compatible with current data, so the dark component is partly degenerate with the uncertain nuclear equation of
state.

A second degeneracy comes from gravity itself. General relativity (GR) has been tested precisely in weak fields
and in vacuum, but much less inside dense matter. A broad class of theories leaves vacuum unchanged and modifies
only how matter sources the metric. In energy-momentum squared gravity (EMSG), the Einstein--Hilbert Lagrangian is
supplemented by a term proportional to $T_{\mu\nu}T^{\mu\nu}$ \cite{Katirci2014,Roshan2016,Board2017}. The
correction is quadratic in the energy density, so it is negligible in the Solar System and in the late Universe
but can be important in neutron-star cores. Akarsu et al.~\cite{Akarsu2018} derived the hydrostatic equilibrium
equations of EMSG and used neutron-star masses and radii to bound the coupling to
$-10^{-38}<\alpha<10^{-37}\,\cmerg$. Later studies examined compact-star structure \cite{Nari2018}, the
correlations between nuclear-matter parameters and stellar observables \cite{Alam2024}, $f$-mode universal
relations \cite{Ghosh2024}, interior curvature \cite{Ghosh2025curv}, and proto-neutron stars \cite{Ghosh2026PNS}.
Akarsu et al.~\cite{Akarsu2024equiv} showed that matter-type theories such as EMSG are equivalent to GR with an
additional modification field that interacts nonminimally with ordinary matter. This viewpoint is the starting point of
the present work. DM-admixed strange quark stars have also been studied in $f(R)$ gravity \cite{Lopes2018}, where
DM and the modification of gravity were found to affect the heaviest stars in a similar way.

Combining DM with modified gravity raises a question that has not been addressed: which of these configurations
are stable? Stars that are unstable to radial perturbations are not astrophysically relevant, so any statement about
the mass, radius or tidal deformability of a DANS requires a stability analysis. For one fluid in GR, stability changes at
the maximum of the mass along a sequence of increasing central density \cite{Harrison1965,Friedman1988}. For two
fluids, the configurations form a two-parameter family, and stability changes on a critical curve in the plane of
the two central densities. Henriques, Liddle and Moorhouse first located this curve from the extrema of the particle
numbers \cite{Henriques1990}. Its relation to the radial mode spectrum was studied in
Refs.~\cite{Leung2012,Kain2021b,Kain2021a,Caballero2024,Kumar2025}, and the equivalence between a zero-frequency radial mode and the
critical-curve criterion was proved recently \cite{Zhou2025}. In EMSG two complications appear. The matter
energy-momentum tensor is not conserved, so it is not clear which quantities act as conserved particle numbers. The
radial pulsation equations of two coupled fluids have also not been derived in this theory.

In this paper we resolve both points. We show that, when each sector couples to the EMSG term through its own
energy-momentum tensor, the full nonlinear dynamics of a DANS in EMSG is that of two barotropic effective fluids in
GR. This result gives the equilibrium equations, the tidal equation and the radial pulsation equations directly, and
it identifies the conserved charges as effective particle numbers. We then compute the radial spectrum and the
stability boundary for DM mass fractions up to $10\%$, and ask whether the additional EMSG contribution to gravity
helps or hinders the accumulation of DM in a stable star. Finally, we combine NICER, gravitational-wave and
radio observations in a Bayesian analysis with nested sampling to constrain $\alpha$ and the DM fraction jointly.

For nuclear matter we use the BSk22 EoS of the Brussels-Montreal group
\cite{Goriely2013,Pearson2018}, for three reasons. First, it is a unified EoS: the crust and the
core follow from the same energy density functional, fitted to the 2353 measured nuclear masses of the 2012
Atomic Mass Evaluation, so no matching between different models is needed at the crust-core boundary, which is
where the relative EMSG correction to the pressure is largest (Sec.~\ref{sec:res_eos}). Second, its analytic
representation \cite{Pearson2018} gives a pressure and a sound speed that vary smoothly with density, as the
tidal and radial pulsation equations require. Third, it is stiff. Its symmetry energy $J=32\,\mathrm{MeV}$ and
its slope $L=68.5\,\mathrm{MeV}$ are the largest among BSk22, BSk24, BSk25 and BSk26 \cite{Pearson2018}, and it
gives $M_{\max}=2.26\,\Msun$ and $R_{1.4}=13.0\,\mathrm{km}$. DM and a positive $\alpha$ both lower the
maximum mass, so a stiff nuclear model is needed for the admixed stars to remain compatible with the
$2\,\Msun$ pulsars over the whole range of $\fdm$ we consider. The price is that BSk22 lies at the stiff end of
present constraints: the mass fits of the same group favour $J\simeq30\,\mathrm{MeV}$ \cite{Pearson2014}, and
DM-free BSk22 stars have $\Lambda_{1.4}\simeq630$, slightly above the GW170817 bound. Our quantitative results
are therefore tied to this choice, and we return to this point in Sec.~\ref{sec:bayes}.

The paper is organized as follows. Section~\ref{sec:theory} presents the field equations, the two-fluid
equilibrium, the tidal equation, the effective thermodynamics and the radial perturbation equations.
Section~\ref{sec:micro} describes the equations of state and the numerical method.
Section~\ref{sec:results} presents the results, Sec.~\ref{sec:bayes} confronts the model with observations in a
Bayesian analysis, and Sec.~\ref{sec:concl} summarizes the conclusions.
Detailed derivations are given in Appendices~\ref{app:theta}--\ref{app:crit}, and the likelihood approximations of the Bayesian analysis are in Appendix~\ref{app:like}. We use $G=c=1$ in the derivations and the signature $(-,+,+,+)$, and quote $\alpha$ in
$\cmerg$.

% ==========================================================================================
\section{Theory}
\label{sec:theory}
% ==========================================================================================
\subsection{Field equations of EMSG}
\label{sec:emsg}
In this section, we briefly review the field equations of EMSG, which provide an extension of general relativity through the inclusion of quadratic contributions to the energy-momentum tensor. We begin by introducing the action and subsequently derive the corresponding field equations governing the gravitational dynamics.
We consider the action of EMSG, given by \cite{Roshan2016,Akarsu2018}
\begin{equation}
S=\int d^4x\sqrt{-g}\left[\frac{R-2\Lambda}{2\kappa}+\alpha\,T_{\mu\nu}T^{\mu\nu}+\mathcal{L}_m\right],
\label{eq:action}
\end{equation}
where $\kappa=8\pi$ and $T_{\mu\nu}=g_{\mu\nu}\mathcal{L}_m-2\partial\mathcal{L}_m/\partial g^{\mu\nu}$. We set $\Lambda=0$. Varying
with respect to $g^{\mu\nu}$ gives
\begin{equation}
\begin{split}
G_{\mu\nu}&=\kappa T_{\mu\nu}+\kappa\alpha\left(g_{\mu\nu}T_{\sigma\rho}T^{\sigma\rho}-2\theta_{\mu\nu}\right),\\
\theta_{\mu\nu}&\equiv T^{\sigma\rho}\frac{\delta T_{\sigma\rho}}{\delta g^{\mu\nu}}
+T_{\sigma\rho}\frac{\delta T^{\sigma\rho}}{\delta g^{\mu\nu}} .
\end{split}
\label{eq:fieldeq}
\end{equation}
For a perfect fluid, $T_{\mu\nu}=(\epsilon+p)u_\mu u_\nu+pg_{\mu\nu}$, with the on-shell Lagrangian
$\mathcal{L}_m=p$, one finds (Appendix~\ref{app:theta})
\begin{equation}
\begin{split}
T_{\mu\nu}T^{\mu\nu}&=\epsilon^2+3p^2,\\
\theta_{\mu\nu}&=-(\epsilon^2+4\epsilon p+3p^2)\,u_\mu u_\nu .
\end{split}
\label{eq:theta}
\end{equation}
Equation~\eqref{eq:fieldeq} can then be written as $G_{\mu\nu}=8\pi\tilde T_{\mu\nu}$ with an effective
energy-momentum tensor of perfect-fluid form,
\begin{align}
\tilde T_{\mu\nu}&=(\et+\pt)u_\mu u_\nu+\pt g_{\mu\nu},\label{eq:Teff}\\
\et&=\epsilon+\alpha\left(\epsilon^2+8\epsilon p+3p^2\right),\label{eq:epseff}\\
\pt&=p+\alpha\left(\epsilon^2+3p^2\right).\label{eq:peff}
\end{align}
Here $\et$ and $\pt$ are the effective energy density and the effective pressure. They are the source of the
metric, while $\epsilon$ and $p$ are the physical energy density and pressure given by the EoS.
For $\alpha=0$ the two are the same.

The effective fluid has the same four-velocity as the physical one, and $\et+\pt=(\epsilon+p)[1+2\alpha(\epsilon+3p)]$.
Equations~\eqref{eq:Teff}--\eqref{eq:peff} hold for any metric and any fluid motion, not only for static stars.
The Bianchi identity implies $\nabla^\mu\tilde T_{\mu\nu}=0$, whereas $\nabla^\mu T_{\mu\nu}\neq0$ for $\alpha\neq0$.
In the equations below, $\alpha$ appears only in the combinations $\alpha\epsilon$ and $\alpha p$, so it has
dimensions of inverse energy density; $\alpha=10^{-38}\,\cmerg$ corresponds to $12.10\,\mathrm{km^2}$ in
geometrized units, since $1\,\mathrm{erg\,cm^{-3}}=8.2627\times10^{-40}\,\mathrm{km^{-2}}$.

\subsection{Two fluids: sector-wise coupling}
\label{sec:twofluid}
In the following, we extend the EMSG framework to a two-fluid system describing a DANS.
The system consists of two distinct matter sectors, namely NM and DM, labelled $X\in\{\NM,\DM\}$, each a perfect fluid with its own four-velocity $u_X^\mu$,
energy density $\epsilon_X$ and pressure $p_X$. The two sectors are assumed to interact only gravitationally.
We implement this assumption by letting each sector couple to the EMSG term through its own energy-momentum tensor,
\begin{equation}
\alpha\,T_{\mu\nu}T^{\mu\nu}\;\longrightarrow\;\alpha\sum_X T^{(X)}_{\mu\nu}T^{(X)\mu\nu}.
\label{eq:sectorwise}
\end{equation}
With Eq.~\eqref{eq:sectorwise}, the matter action is a sum of two terms, each depending on the metric and on the
variables of one sector only. Diffeomorphism invariance of each term then implies that each effective tensor
$\tilde T^{(X)}_{\mu\nu}$, built from Eqs.~\eqref{eq:Teff}--\eqref{eq:peff} with $(\epsilon_X,p_X,u_X)$, is separately
conserved, and the field equations read
\begin{equation}
G_{\mu\nu}=8\pi\sum_X\tilde T^{(X)}_{\mu\nu},\qquad \nabla^\mu\tilde T^{(X)}_{\mu\nu}=0 .
\label{eq:twofluidfield}
\end{equation}
If instead the total tensor $T_{\mu\nu}=\sum_XT^{(X)}_{\mu\nu}$ is inserted in Eq.~\eqref{eq:action}, the action
contains the cross term $2\alpha\,T^{(\NM)}_{\mu\nu}T^{(\DM)\mu\nu}$, which is a direct, nongravitational coupling
between the sectors. For comoving static fluids it adds
$2\alpha[\epsilon_\NM\epsilon_\DM+4(\epsilon_\NM p_\DM+\epsilon_\DM p_\NM)+3p_\NM p_\DM]$ to the total effective
energy density, and the two sectors are no longer separately conserved. Equation~\eqref{eq:sectorwise} is therefore
the form of EMSG that is consistent with the usual definition of a DANS, and it is the form used throughout this
work. This is a modelling assumption. Our results hold for this particular way of extending EMSG to several matter
sectors, and not for every possible two-fluid version of the theory.

Equation~\eqref{eq:twofluidfield} has an important consequence: a DANS in EMSG is dynamically identical to a
DANS in GR made of two effective fluids. The coupling $\alpha$ enters only through the maps
$(\epsilon_X,p_X)\mapsto(\et_X,\pt_X)$. All results of this paper follow from this statement.

\subsection{Equilibrium}
\label{sec:tov}
To investigate the stellar structure of a DANS, we consider its static, spherically symmetric equilibrium
configuration. The equilibrium equations can be obtained by solving the corresponding GR-like TOV equations
for the effective fluids. Accordingly, we write the spacetime metric as
\begin{equation}
ds^2=-e^{\nu(r)}dt^2+e^{\lambda(r)}dr^2+r^2d\Omega^2,\qquad e^{-\lambda}=1-\frac{2m(r)}{r}.
\end{equation}
The $tt$ and $rr$ components of Eq.~\eqref{eq:twofluidfield} and the radial component of each conservation law
give (Appendix~\ref{app:tov})
\begin{align}
\frac{dm_X}{dr}&=4\pi r^2\et_X,\qquad m=\sum_Xm_X,\label{eq:tov_m}\\
\frac{d\nu}{dr}&=\frac{2\left(m+4\pi r^3\pt\right)}{r(r-2m)},\qquad \pt=\sum_X\pt_X,\label{eq:tov_nu}\\
\frac{dp_X}{dr}&=-\frac{(\epsilon_X+p_X)\left[1+2\alpha(\epsilon_X+3p_X)\right]}
{1+2\alpha\epsilon_X\left(c_{s,X}^{-2}+3p_X/\epsilon_X\right)}\,\frac{m+4\pi r^3\pt}{r(r-2m)},\label{eq:tov_p}
\end{align}
where $c_{s,X}^2=dp_X/d\epsilon_X$ is the squared sound speed of fluid $X$. For a single fluid,
Eq.~\eqref{eq:tov_p} is identical to Eq.~(14) of Ref.~\cite{Akarsu2018}, and for $\alpha=0$ it is the two-fluid
Tolman-Oppenheimer-Volkoff equation \cite{Sandin2009,Leung2011}. Each fluid has its own surface $R_X$, where $p_X=0$.
The stellar radius is $R=\max_XR_X$ and the gravitational mass is $M=m(R)$, which is also the mass of the exterior
Schwarzschild metric because $\et=\pt=0$ in vacuum. We define the DM mass fraction
\begin{equation}
\fdm=\frac{M_\DM}{M},\qquad M_X=m_X(R_X).
\end{equation}
The total mass can be split into a part $\int_0^R4\pi r^2\sum_X\epsilon_X\,dr$ and the EMSG part
\begin{equation}
M_{\rm EMSG}=\int_0^R4\pi r^2\sum_X\alpha\left(\epsilon_X^2+8\epsilon_Xp_X+3p_X^2\right)dr .
\label{eq:Memsg}
\end{equation}
For $\alpha>0$, $M_{\rm EMSG}>0$ is the additional gravitating energy generated by the matter; we refer to it as
the extra gravity of EMSG. EMSG also adds the pressure $\alpha(\epsilon^2+3p^2)$, which supports the star against
gravity. Section~\ref{sec:res_profiles} compares the two effects. These competing effects of EMSG are also reflected in the tidal properties of a DANS. We therefore quantify
their impact through the static quadrupolar tidal response and the associated tidal deformability.

\subsection{Tidal deformability}
\label{sec:tidal}
The static, even-parity, $\ell=2$ metric perturbation $H(r)$ obeys the GR equation with the effective fluids as
the source. With $y=rH'/H$ \cite{Hinderer2008,Postnikov2010},
\begin{align}
&r\frac{dy}{dr}+y^2+y\,e^{\lambda}\left[1+4\pi r^2(\pt-\et)\right]+r^2Q=0,\label{eq:tidal}\\
&Q=4\pi e^{\lambda}\left[5\et+9\pt+\sum_X\frac{\et_X+\pt_X}{\tilde c_{s,X}^2}\right]-\frac{6e^{\lambda}}{r^2}-\nu'^2,
\nonumber
\end{align}
with $y(0)=2$ and $\et=\sum_X\et_X$. The last term in the bracket comes from
$\delta\et_X=(d\et_X/d\pt_X)\delta\pt_X$, so it contains the effective sound speed
\begin{equation}
\ct^2\equiv\frac{d\pt}{d\et}=\frac{c_s^2+2\alpha\epsilon+6\alpha pc_s^2}
{1+2\alpha\epsilon+8\alpha p+8\alpha\epsilon c_s^2+6\alpha pc_s^2}.
\label{eq:cs2eff}
\end{equation}
The Love number $k_2$ follows from $y(R)$ and $C=M/R$ with the standard GR expression \cite{Hinderer2008}, and
$\Lambda=2k_2/(3C^5)$. To connect the effective-fluid description with the conserved matter content of the star, we next formulate the
effective thermodynamics and define the corresponding conserved particle numbers.

\subsection{Effective thermodynamics and conserved particle numbers}
\label{sec:thermo}
The projection of $\nabla^\mu\tilde T^{(X)}_{\mu\nu}=0$ along $u_X^\nu$ is
$u_X^\mu\nabla_\mu\et_X=-(\et_X+\pt_X)\nabla_\mu u_X^\mu$. For a cold, barotropic fluid, $\et_X$ and $\pt_X$ are
functions of $\epsilon_X$ only, so we can define an effective particle density $\nt_X(\epsilon_X)$ through
\begin{equation}
\frac{d\ln\nt_X}{d\epsilon_X}=\frac{1}{\et_X+\pt_X}\frac{d\et_X}{d\epsilon_X},
\qquad \nt_X\to n_X\ \ (\epsilon_X\to0),
\label{eq:ntilde}
\end{equation}
and the energy equation becomes the continuity equation
\begin{equation}
\nabla_\mu\left(\nt_Xu_X^\mu\right)=0 .
\label{eq:ncons}
\end{equation}
The physical particle density $n_X$, defined by the first law $d\ln n_X=d\epsilon_X/(\epsilon_X+p_X)$, is
not conserved for $\alpha\ne0$. To first order in $\alpha$,
\begin{equation}
\begin{split}
\nabla_\mu(n_Xu_X^\mu)={}&\alpha\left(2p_X+8\epsilon_Xc_{s,X}^2+6p_Xc_{s,X}^2\right)\\
&\times n_X\,\nabla_\mu u_X^\mu+O(\alpha^2).
\end{split}
\label{eq:nnoncons}
\end{equation}
This is the microscopic form of $\nabla^\mu T_{\mu\nu}\neq0$ in EMSG. The conserved charges of a DANS are therefore
\begin{equation}
\Nt_X=\int_0^{R_X}4\pi r^2e^{\lambda/2}\,\nt_X\,dr ,
\label{eq:Ntilde}
\end{equation}
and the effective adiabatic index that controls the response to compression is
\begin{equation}
\Gt_X=\frac{\et_X+\pt_X}{\pt_X}\,\tilde c_{s,X}^2=\frac{\nt_X}{\pt_X}\frac{d\pt_X}{d\nt_X}.
\label{eq:Gamma}
\end{equation}
We assume that a perturbed fluid element stays on its zero-temperature barotrope, which is appropriate for the
lowest radial modes of cold matter. This allows us to investigate the radial stability of the equilibrium
configurations and determine the corresponding oscillation frequencies.

\subsection{Radial oscillations}
\label{sec:radial}
Let each fluid be displaced radially by $\xi_X(t,r)=r\zeta_X(r)e^{i\omega t}$, and let $\Delta\pt_X$ be the
Lagrangian perturbation of its effective pressure. Linearizing Eq.~\eqref{eq:twofluidfield} and Eq.~\eqref{eq:ncons}
gives (Appendix~\ref{app:radial})
\begin{align}
\frac{d\zeta_X}{dr}&=-\frac{1}{r}\left(3\zeta_X+\frac{\Delta\pt_X}{\Gt_X\pt_X}\right)-\frac{\lambda'}{2}\zeta_X\nonumber\\
&\quad+4\pi re^{\lambda}\sum_Ya_Y\zeta_Y,\label{eq:puls1}\\
\frac{d\Delta\pt_X}{dr}&=a_Xr\zeta_X\left[\omega^2e^{\lambda-\nu}-8\pi\pt e^{\lambda}+\frac{\nu'^2}{4}
+\frac{3\nu'-\lambda'}{2r}\right]\nonumber\\
&\quad+4\pi re^{\lambda}a_X\sum_Y\left(a_Y\zeta_Y-\Delta\pt_Y\right)-\frac{\nu'}{2}\Delta\pt_X,\label{eq:puls2}
\end{align}
where $a_X\equiv\et_X+\pt_X$ and $\lambda'=8\pi re^{\lambda}\et-(e^\lambda-1)/r$. The two fluids are coupled only
through the metric perturbation, i.e., through the sums over $Y$. Regularity at the centre requires
\begin{equation}
\Delta\pt_X(0)=-3\Gt_X\pt_X\,\zeta_X(0),
\label{eq:bc0}
\end{equation}
and the Lagrangian pressure perturbation must vanish at each surface,
\begin{equation}
\Delta\pt_X(R_X)=0 .
\label{eq:bcR}
\end{equation}
Outside $R_X$ the terms of fluid $X$ are absent. For one fluid, Eqs.~\eqref{eq:puls1}--\eqref{eq:puls2} reduce to the
equations of Chanmugam \cite{Chanmugam1977} in the form of Kokkotas and Ruoff \cite{Kokkotas2001}, with
$\epsilon,p,\Gamma$ replaced by $\et,\pt,\Gt$; for $\alpha=0$ they agree with the two-fluid equations of
Refs.~\cite{Kain2021b,Caballero2024}. A single-fluid version of the EMSG radial problem was given in Appendix~A of
Ref.~\cite{Akarsu2018}.

Equations~\eqref{eq:puls1}--\eqref{eq:bcR} form a linear eigenvalue problem for $\omega^2$. Because the problem is
that of two perfect fluids in GR, it can be written in self-adjoint form, so the eigenvalues are real and bounded
from below \cite{Chandrasekhar1964,Caballero2024}. A star is stable if the lowest eigenvalue satisfies
$\omega_0^2>0$. The eigenvalues are found by integrating two independent regular solutions,
$(\zeta_\NM,\zeta_\DM)(0)=(1,0)$ and $(0,1)$, and requiring that the $2\times2$ determinant formed by their
values of $\Delta\pt_X(R_X)$ vanishes. The radial stability criterion allows us to identify the boundary between stable and unstable stellar configurations. We therefore construct the critical curve in the two-fluid parameter space to delineate the region of radial stability.

\subsection{Critical curve}
\label{sec:critical}
At fixed $\alpha$ and fixed equations of state, equilibria form a two-parameter family labelled by the central
energy densities $(\epsilon_{c,\NM},\epsilon_{c,\DM})$. A zero-frequency mode, $\omega_0^2=0$, is a static
perturbation that connects two neighbouring equilibria without changing the conserved charges. By
Eq.~\eqref{eq:ncons}, these charges are $\Nt_\NM$ and $\Nt_\DM$. Hence the stability boundary is the curve
\begin{equation}
\mathcal{D}\equiv\det\frac{\partial(\ln\Nt_\NM,\ln\Nt_\DM)}{\partial(\ln\epsilon_{c,\NM},\ln\epsilon_{c,\DM})}=0
\label{eq:critical}
\end{equation}
that bounds the region of low central densities (Appendix~\ref{app:crit}). For GR this is the criterion of
Ref.~\cite{Henriques1990}, proved in Ref.~\cite{Zhou2025}. In EMSG the effective particle numbers must be used:
Eq.~\eqref{eq:critical} with the physical numbers $N_X$ gives a different curve, which does not coincide with
$\omega_0^2=0$ (Sec.~\ref{sec:res_crit}). For a single fluid, Eq.~\eqref{eq:critical} reduces to
$d\Nt/d\epsilon_c=0$, which coincides with $dM/d\epsilon_c=0$ \cite{Harrison1965}, so the maximum-mass criterion
used in Ref.~\cite{Akarsu2018} is exact for one fluid in EMSG. Along a sequence of fixed $\fdm$ the maximum of
$M$ is close to, but in general not exactly at, the onset of instability.

% ==========================================================================================
\section{Microphysics and numerical method}
\label{sec:micro}
We now specify the microphysical inputs and numerical framework employed to construct the stellar models and investigate their properties. In particular, we describe the equations of state adopted for the two matter components and the numerical implementation used throughout this work.
% ==========================================================================================
\subsection{Equations of state}
For NM we use the unified Brussels-Montreal BSk22 EoS \cite{Goriely2013,Pearson2018}, through the
analytic fit $P(\rho)$ of Ref.~\cite{Pearson2018}, with $\rho=\epsilon/c^2$. We obtain $c_s^2$ by differentiating
the fit analytically. In GR without DM this gives $M_{\max}=2.265\,\Msun$ at $R=11.2\,\mathrm{km}$ and
$R_{1.4}=13.04\,\mathrm{km}$, in agreement with Ref.~\cite{Pearson2018}.

DM is a degenerate gas of spin-$1/2$ fermions of mass $m_\chi$ with a repulsive interaction mediated by a vector
boson of mass $m_\phi$ and coupling $g$, treated in the mean-field approximation \cite{Nelson2019}. With
$x=k_F/m_\chi$ and $n=m_\chi^3x^3/3\pi^2$ (in units $\hbar=c=1$),
\begin{align}
\epsilon_\DM&=\frac{m_\chi^4}{8\pi^2}\left[x(1+2x^2)\sqrt{1+x^2}-\sinh^{-1}x\right]+\frac{g^2n^2}{2m_\phi^2},\\
p_\DM&=\frac{m_\chi^4}{8\pi^2}\left[x\left(\tfrac{2}{3}x^2-1\right)\sqrt{1+x^2}+\sinh^{-1}x\right]+\frac{g^2n^2}{2m_\phi^2}.
\end{align}
We take $m_\chi=1\,\mathrm{GeV}$, $m_\phi=1\,\mathrm{keV}$ and $g=10^{-5}$, so the interaction strength is
$y=gm_\chi/m_\phi=10$. For these parameters and $\fdm\le10\%$, the DM forms a core inside the NM, with radius
$R_\DM\simeq7$--$10\,\mathrm{km}$ in a $1.4\,\Msun$ star, so $R=R_\NM$.

\subsection{Numerical method}
Equations~\eqref{eq:tov_m}--\eqref{eq:tov_p}, the tidal equation~\eqref{eq:tidal}, the mass integrals and
Eq.~\eqref{eq:Ntilde} are integrated together from the centre with an adaptive integrator at a relative tolerance of
$10^{-8}$, in geometrized units with lengths in km. The NM surface is placed at $\rho=10^6\,\mathrm{g\,cm^{-3}}$ and
the DM surface at $\epsilon_\DM=10^{-10}\epsilon_{c,\DM}$. For a given $\epsilon_{c,\NM}$, the central DM density that
gives the required $\fdm$ is found by a one-dimensional root search. We compute sequences for $\fdm=0$, $2$, $4$, $6$,
$8$ and $10\%$, with 40 values of $\rho_{c,\NM}$ between $10^{14.35}$ and $10^{15.65}\,\mathrm{g\,cm^{-3}}$ for each
$\alpha$.

The pulsation equations are integrated with a fourth-order Runge-Kutta scheme on a grid of about $1900$ points that
is refined towards both surfaces, with the background quantities interpolated from the equilibrium solution. The
eigenfrequencies are found by shooting: two independent solutions that are regular at the centre are integrated
outwards, the determinant of their values of $\Delta\pt_X$ at the two surfaces is evaluated on a grid of $\omega^2$,
and its zeros are refined by bracketing. Increasing the number of grid points to $4600$ changes the three lowest
frequencies by less than $10^{-5}$ (relative).

The method passes three independent checks. For a single fluid, $\omega_0^2$ vanishes at
the maximum mass to within $\Delta\log_{10}\epsilon_c<5\times10^{-5}$ for $\alpha=0$, $2$ and
$5\times10^{-38}\,\cmerg$. For two fluids, the zero of $\omega_0^2$ along a ray in the
$(\epsilon_{c,\NM},\epsilon_{c,\DM})$ plane coincides with the zero of Eq.~\eqref{eq:critical} to $10^{-5}$ in
$\log_{10}\epsilon_{c,\NM}$, in GR and in EMSG. Finally, an independent integration of the equilibrium equations in
natural units reproduces $M$, $R$ and $\Lambda$ to better than $0.3\%$.

% ==========================================================================================
\section{Results}
\label{sec:results}
% ==========================================================================================
We consider $\alpha\in\{-1,0,1,2,3,4,5\}\times10^{-38}\,\cmerg$, i.e., the range allowed by
Ref.~\cite{Akarsu2018}, with the negative value at its lower edge, and DM mass fractions
$\fdm=0$, $2$, $4$, $6$, $8$ and $10\%$. The main numbers are collected in Table~\ref{tab:summary}.

\begin{table*}
\caption{Properties of DANS along sequences of fixed DM mass fraction. $M_{\max}$ and $R(M_{\max})$: maximum mass
and its radius; $M_{\rm on}$: mass at the onset of instability, $\omega_0^2=0$; $R_{1.4}$, $\Lambda_{1.4}$: radius
and tidal deformability of a $1.4\,\Msun$ star; $\nu_{\NM}$, $\nu_{\DM}$: frequencies of the fundamental
NM-dominated and DM-dominated radial modes at $1.4\,\Msun$; $R_{\DM,1.4}$: radius of the DM core at $1.4\,\Msun$.
$\alpha$ in units of $10^{-38}\,\cmerg$.}
\label{tab:summary}
\begin{ruledtabular}
\begin{tabular}{rrcccccccc}
$\fdm$ & $\alpha$ & $M_{\max}\,[\Msun]$ & $R(M_{\max})\,[\mathrm{km}]$ & $M_{\rm on}\,[\Msun]$ &
$R_{1.4}\,[\mathrm{km}]$ & $\Lambda_{1.4}$ & $\nu_{\NM}\,[\mathrm{kHz}]$ & $\nu_{\DM}\,[\mathrm{kHz}]$ &
$R_{\DM,1.4}\,[\mathrm{km}]$\\
\hline
$0\%$ & $-1$ & 2.327 & 10.81 & 2.327 & 12.77 & 582 & 2.895 & -- & --\\
 & $0$ & 2.265 & 11.19 & 2.265 & 13.04 & 630 & 2.791 & -- & --\\
 & $1$ & 2.231 & 11.42 & 2.231 & 13.33 & 682 & 2.694 & -- & --\\
 & $2$ & 2.210 & 11.62 & 2.210 & 13.62 & 743 & 2.601 & -- & --\\
 & $3$ & 2.197 & 11.81 & 2.197 & 13.92 & 810 & 2.512 & -- & --\\
 & $4$ & 2.190 & 12.00 & 2.190 & 14.23 & 885 & 2.425 & -- & --\\
 & $5$ & 2.187 & 12.19 & 2.187 & 14.55 & 969 & 2.343 & -- & --\\
\hline
$2\%$ & $-1$ & 2.276 & 10.63 & 2.276 & 12.59 & 509 & 2.923 & 3.706 & 6.78\\
 & $0$ & 2.211 & 11.04 & 2.211 & 12.85 & 549 & 2.821 & 3.666 & 6.87\\
 & $1$ & 2.176 & 11.27 & 2.176 & 13.13 & 595 & 2.725 & 3.623 & 6.96\\
 & $2$ & 2.154 & 11.47 & 2.154 & 13.41 & 646 & 2.634 & 3.579 & 7.05\\
 & $3$ & 2.140 & 11.66 & 2.140 & 13.70 & 704 & 2.547 & 3.533 & 7.15\\
 & $4$ & 2.132 & 11.85 & 2.132 & 14.00 & 768 & 2.462 & 3.485 & 7.25\\
 & $5$ & 2.129 & 12.04 & 2.129 & 14.31 & 840 & 2.381 & 3.436 & 7.35\\
\hline
$4\%$ & $-1$ & 2.227 & 10.45 & 2.227 & 12.42 & 449 & 2.931 & 3.720 & 7.60\\
 & $0$ & 2.160 & 10.90 & 2.160 & 12.67 & 484 & 2.833 & 3.675 & 7.70\\
 & $1$ & 2.124 & 11.13 & 2.124 & 12.94 & 524 & 2.740 & 3.627 & 7.81\\
 & $2$ & 2.101 & 11.33 & 2.101 & 13.21 & 568 & 2.652 & 3.579 & 7.92\\
 & $3$ & 2.087 & 11.52 & 2.087 & 13.49 & 618 & 2.567 & 3.529 & 8.03\\
 & $4$ & 2.079 & 11.71 & 2.079 & 13.78 & 675 & 2.485 & 3.478 & 8.15\\
 & $5$ & 2.076 & 11.90 & 2.076 & 14.08 & 737 & 2.406 & 3.426 & 8.26\\
\hline
$6\%$ & $-1$ & 2.180 & 10.28 & 2.180 & 12.25 & 398 & 2.927 & 3.750 & 8.10\\
 & $0$ & 2.110 & 10.76 & 2.110 & 12.50 & 429 & 2.834 & 3.699 & 8.21\\
 & $1$ & 2.074 & 11.00 & 2.074 & 12.75 & 464 & 2.744 & 3.646 & 8.33\\
 & $2$ & 2.052 & 11.20 & 2.052 & 13.02 & 503 & 2.660 & 3.593 & 8.45\\
 & $3$ & 2.038 & 11.38 & 2.038 & 13.29 & 547 & 2.577 & 3.539 & 8.57\\
 & $4$ & 2.030 & 11.57 & 2.030 & 13.57 & 596 & 2.500 & 3.485 & 8.70\\
 & $5$ & 2.027 & 11.76 & 2.027 & 13.86 & 651 & 2.423 & 3.430 & 8.82\\
\hline
$8\%$ & $-1$ & 2.133 & 10.11 & 2.133 & 12.08 & 354 & 2.916 & 3.791 & 8.45\\
 & $0$ & 2.063 & 10.63 & 2.063 & 12.32 & 382 & 2.824 & 3.732 & 8.57\\
 & $1$ & 2.027 & 10.86 & 2.027 & 12.57 & 412 & 2.741 & 3.675 & 8.70\\
 & $2$ & 2.005 & 11.06 & 2.005 & 12.83 & 447 & 2.657 & 3.617 & 8.82\\
 & $3$ & 1.992 & 11.25 & 1.992 & 13.10 & 486 & 2.581 & 3.559 & 8.96\\
 & $4$ & 1.984 & 11.44 & 1.984 & 13.37 & 529 & 2.504 & 3.501 & 9.09\\
 & $5$ & 1.981 & 11.62 & 1.981 & 13.66 & 578 & 2.433 & 3.442 & 9.23\\
\hline
$10\%$ & $-1$ & 2.088 & 9.90 & 2.087 & 11.92 & 316 & 2.895 & 3.838 & 8.72\\
 & $0$ & 2.017 & 10.50 & 2.017 & 12.15 & 341 & 2.809 & 3.774 & 8.85\\
 & $1$ & 1.982 & 10.74 & 1.982 & 12.39 & 368 & 2.727 & 3.711 & 8.98\\
 & $2$ & 1.961 & 10.93 & 1.961 & 12.65 & 399 & 2.650 & 3.648 & 9.12\\
 & $3$ & 1.948 & 11.12 & 1.948 & 12.90 & 433 & 2.575 & 3.586 & 9.25\\
 & $4$ & 1.941 & 11.30 & 1.941 & 13.17 & 472 & 2.503 & 3.524 & 9.40\\
 & $5$ & 1.938 & 11.48 & 1.938 & 13.45 & 515 & 2.434 & 3.461 & 9.54\\

\end{tabular}
\end{ruledtabular}
\end{table*}

\subsection{Effective equation of state}
\label{sec:res_eos}
\begin{figure*}
\includegraphics[width=0.85\textwidth]{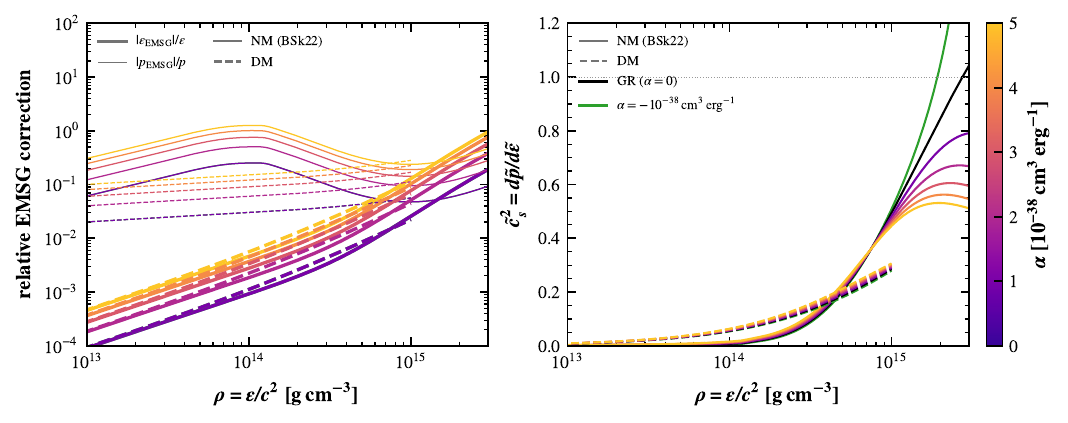}
\caption{Left: relative EMSG corrections to the energy density (thick lines) and to the pressure (thin lines) as
functions of the physical density, for NM (BSk22, solid) and DM (dashed). Right: effective squared sound speed
$\ct^2=d\pt/d\et$ for NM (solid) and DM (dashed); the grey dotted line marks $\ct^2=1$. Line colours give $\alpha$
(colour bar); black: GR; green: $\alpha=-10^{-38}\,\cmerg$ (in the left panel it coincides with
$\alpha=10^{-38}\,\cmerg$).}
\label{fig:eos}
\end{figure*}

Because the dynamics are those of effective fluids, the effect of $\alpha$ is easiest to understand from the
effective EoS and the effective sound speed $\ct^2$, shown in Fig.~\ref{fig:eos}. Two features
matter. First, the EMSG pressure $\alpha(\epsilon^2+3p^2)$ is a much larger fraction of $p$ than the EMSG energy
density is of $\epsilon$, because $p\ll\epsilon$. The ratio $p_{\rm EMSG}/p\simeq\alpha\epsilon^2/p$ is largest where
$p/\epsilon$ is smallest, i.e., near the crust-core transition: for $\alpha=5\times10^{-38}\,\cmerg$ it exceeds
unity at $\rho\simeq10^{14}\,\mathrm{g\,cm^{-3}}$, is $50\%$ at $3\times10^{14}\,\mathrm{g\,cm^{-3}}$ and $25\%$ at
$7\times10^{14}\,\mathrm{g\,cm^{-3}}$, while $\epsilon_{\rm EMSG}/\epsilon$ is only $1.6\%$ and $7\%$ at the last two
densities. The effective EoS is therefore considerably stiffer than BSk22 in the outer core.
Second, at higher densities the EMSG energy density catches up: at $2\times10^{15}\,\mathrm{g\,cm^{-3}}$ the
corrections are $+32\%$ in $p$ and $+47\%$ in $\epsilon$, and $\ct^2$ falls from $0.85$ to $0.53$. For $\alpha>0$,
EMSG thus stiffens the outer core and softens the inner core. For $\alpha<0$ the trends are reversed. In
particular, $\ct^2$ grows at high density, and for $\alpha=-10^{-38}\,\cmerg$ it exceeds unity above
$\rho\simeq1.9\times10^{15}\,\mathrm{g\,cm^{-3}}$. Since $\ct$ is the speed of sound in the effective fluid,
causality gives an additional condition on negative $\alpha$. BSk22 itself becomes acausal only above
$2.7\times10^{15}\,\mathrm{g\,cm^{-3}}$, beyond the central density $2.3\times10^{15}\,\mathrm{g\,cm^{-3}}$ of its
maximum-mass star, whereas for $\alpha=-10^{-38}\,\cmerg$ the stable stars heavier than about $2.28\,\Msun$
(without DM) have $\ct>1$ in their centres. The DM EoS is modified much less, because the DM core is
less dense: $\rho_{c,\DM}=1.0$--$3.3\times10^{14}\,\mathrm{g\,cm^{-3}}$ in the $1.4\,\Msun$ stars with
$\fdm\le10\%$. Even at the centre of the $\fdm=10\%$ star the corrections for $\alpha=5\times10^{-38}\,\cmerg$ are
$18\%$ in $p_\DM$ and $1.7\%$ in $\epsilon_\DM$.

\subsection{Mass, radius and tidal deformability}
\label{sec:res_mr}
\begin{figure*}
\includegraphics[width=0.95\textwidth]{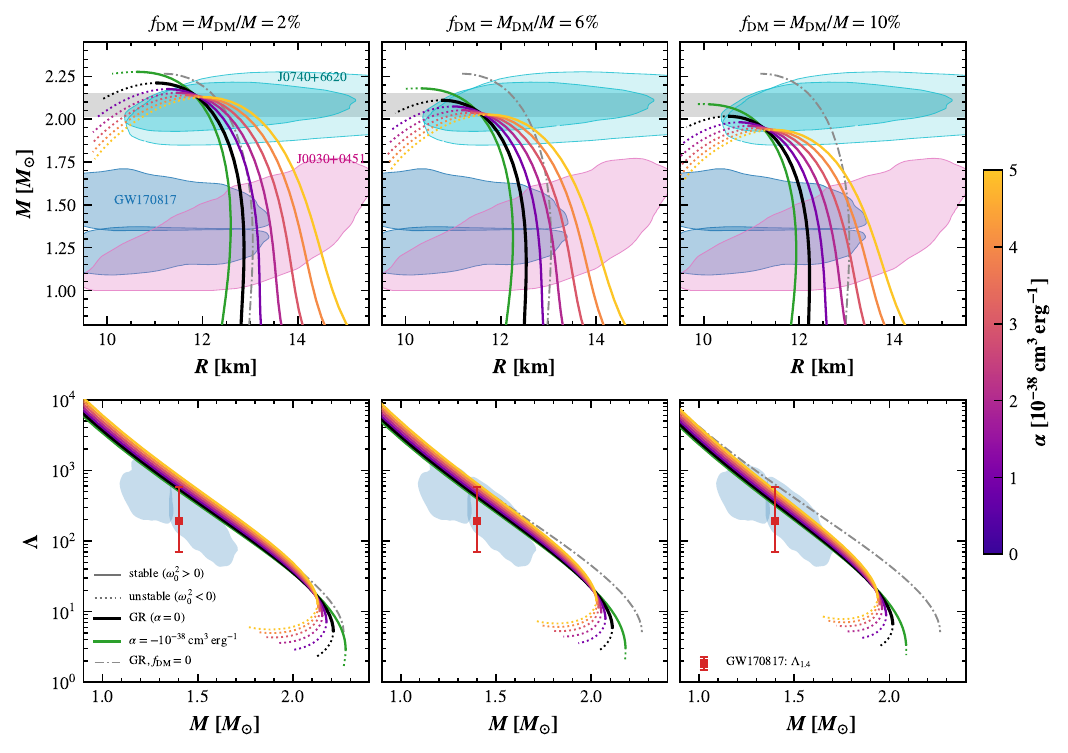}
\caption{Mass-radius (top) and $\Lambda$-$M$ (bottom) relations for $\fdm=2\%$, $6\%$ and $10\%$. Solid lines:
stable stars ($\omega_0^2>0$); dotted lines: unstable stars ($\omega_0^2<0$). The change from solid to dotted is at
$\omega_0^2=0$, which for two fluids lies slightly before the maximum mass (Fig.~\ref{fig:w0}). Line colours give $\alpha$ (colour bar);
black: GR; green: $\alpha=-10^{-38}\,\cmerg$; grey dash-dotted: GR without DM. Shaded regions at $90\%$ credibility:
GW170817 (blue) \cite{GW170817}, PSR J0740+6620 (cyan; darker: Ref.~\cite{Salmi2024}, lighter:
Ref.~\cite{Miller2021}) and PSR J0030+0451 (pink) \cite{Riley2019}. Grey horizontal band: $1\sigma$ mass of PSR
J0740+6620 \cite{Fonseca2021}. Red square with error bar: $\Lambda_{1.4}=190^{+390}_{-120}$ \cite{GW170817}.}
\label{fig:mr}
\end{figure*}

\begin{figure*}
\includegraphics[width=0.85\textwidth]{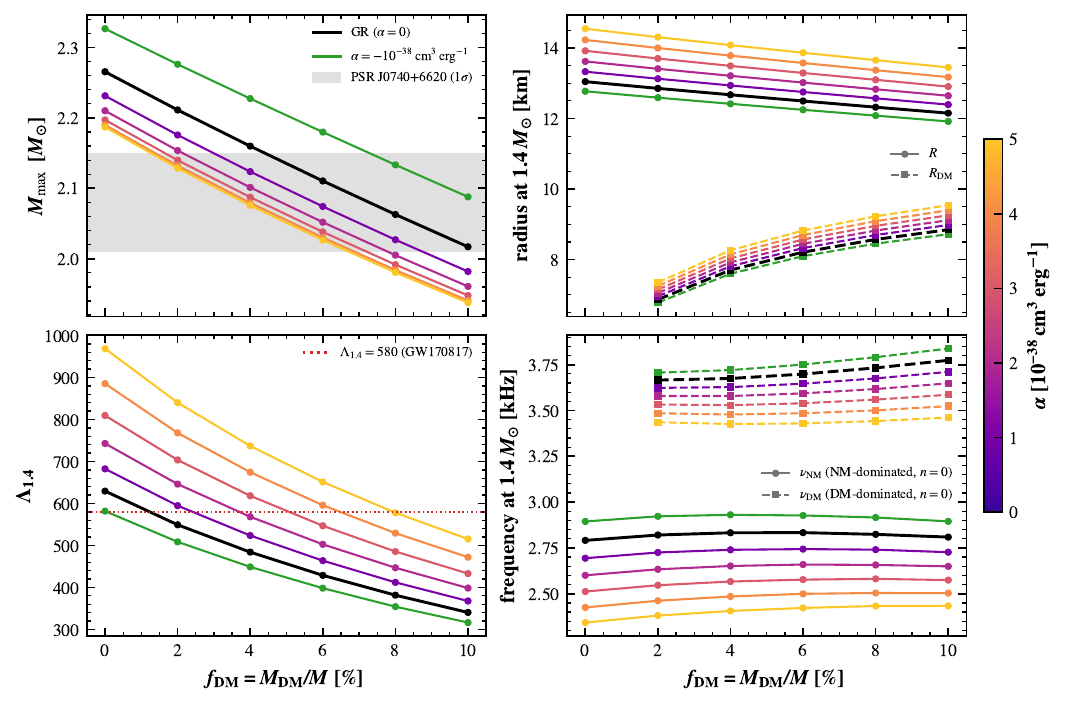}
\caption{Dependence on the DM mass fraction. Top left: maximum mass; grey band: $1\sigma$ mass of PSR J0740+6620
\cite{Fonseca2021}. Top right: stellar radius $R$ (solid, circles) and DM core radius $R_\DM$ (dashed, squares) of a
$1.4\,\Msun$ star. Bottom left: tidal deformability of a $1.4\,\Msun$ star; red dotted line: GW170817 upper bound
$\Lambda_{1.4}=580$ \cite{GW170817}. Bottom right: frequencies of the fundamental NM-dominated (solid, circles) and
DM-dominated (dashed, squares) radial modes of a $1.4\,\Msun$ star. Line colours give $\alpha$ (colour bar); black: GR;
green: $\alpha=-10^{-38}\,\cmerg$.}
\label{fig:fdm}
\end{figure*}

Fig.~\ref{fig:mr} shows the mass-radius and $\Lambda$-$M$ relations for $\fdm=2$, $6$ and $10\%$, and
Fig.~\ref{fig:fdm} summarizes how the maximum mass and the properties of a $1.4\,\Msun$ star depend on $\fdm$ and
$\alpha$. In GR the DM core makes the star more compact. Each percent of DM lowers $M_{\max}$ by about
$0.025\,\Msun$, from $2.265\,\Msun$ without DM to $2.017\,\Msun$ at $\fdm=10\%$; $R_{1.4}$ decreases from $13.04$
to $12.15\,\mathrm{km}$ and $\Lambda_{1.4}$ from $630$ to $341$. Positive $\alpha$ acts in the opposite direction
on $R$ and $\Lambda$ and in the same direction on $M_{\max}$. For $\alpha=5\times10^{-38}\,\cmerg$ the radius of the
$1.4\,\Msun$ star grows by $1.3$--$1.5\,\mathrm{km}$ and its tidal deformability by $51$--$54\%$ for all
$\fdm\le10\%$, while $M_{\max}$ decreases by about $0.08\,\Msun$, from $2.017$ to $1.938\,\Msun$ at $\fdm=10\%$. The
growth of $R$ and $\Lambda$ comes from the stiffening of the outer core and the decrease of $M_{\max}$ from the
softening of the inner core. Both effects of $\alpha$ are nearly independent of $\fdm$, so they add to the effects
of DM almost linearly. Negative $\alpha$ gives the opposite trends.

The radius therefore cannot distinguish DM from EMSG. A star with DM fraction $\fdm$ in EMSG has the same $R_{1.4}$
as a DM-free GR star, $13.04\,\mathrm{km}$, if $\alpha\simeq0.35\,(\fdm/1\%)\times10^{-38}\,\cmerg$: we find
$\alpha=0.70$, $1.39$, $2.10$, $2.80$ and $3.52\times10^{-38}\,\cmerg$ for $\fdm=2$, $4$, $6$, $8$ and $10\%$.
Along this degenerate family, however, $\Lambda_{1.4}$ falls from $630$ to $581$, $541$, $507$, $478$ and $453$, and
$M_{\max}$ from $2.27$ to $2.19$, $2.12$, $2.05$, $1.99$ and $1.94\,\Msun$, so the degeneracy is broken when $R$,
$\Lambda$ and $M_{\max}$ are combined.

With BSk22, two observations restrict the $(\fdm,\alpha)$ plane. The bound $\Lambda_{1.4}\lesssim580$ from GW170817
\cite{GW170817} is not satisfied by DM-free GR stars; it requires $\alpha\lesssim 0.7$, $2.2$ and
$3.7\times10^{-38}\,\cmerg$ for $\fdm=2$, $4$ and $6\%$, and it is satisfied for all $\alpha\le5\times10^{-38}\,\cmerg$
when $\fdm\ge8\%$. Conversely, a maximum mass above the lower $1\sigma$ limit $2.01\,\Msun$ of PSR J0740+6620
\cite{Fonseca2021} requires $\alpha\lesssim1.8\times10^{-38}\,\cmerg$ for $\fdm=8\%$ and
$\alpha\lesssim0.2\times10^{-38}\,\cmerg$ for $\fdm=10\%$. Positive $\alpha$ therefore helps a DM-rich star to satisfy the tidal constraint but makes it harder to support
$2\,\Msun$. Taken together, the two bounds allow $\alpha\lesssim0.7$, $2.2$, $3.7$, $1.8$ and $0.2\times10^{-38}\,\cmerg$
for $\fdm=2$, $4$, $6$, $8$ and $10\%$, and require $\alpha\lesssim-10^{-38}\,\cmerg$ without DM; the largest positive
$\alpha$ is allowed for $\fdm\simeq6\%$. These statements depend on the nuclear EoS and should not be read as model-independent
constraints on $\alpha$ or $\fdm$; a quantitative treatment of all observations is given in Sec.~\ref{sec:bayes}.

For negative $\alpha$ the effective sound speed can become larger than the speed of light at high density
(Sec.~\ref{sec:res_eos}). Since $\ct$ is the speed at which sound travels in the effective fluid, it must stay
below 1 inside every stable star. For BSk22 without DM this requires $\alpha\gtrsim-0.28\times10^{-38}\,\cmerg$.
With DM the limit is stricter, about $-0.1\times10^{-38}\,\cmerg$ at $\fdm=10\%$, because the most massive
stable star then has a denser nuclear core. The DM sound speed stays below 1 in all our models. The value
$\alpha\simeq-10^{-38}\,\cmerg$ found above is therefore not allowed. At the causal limit a star without DM still
has $\Lambda_{1.4}=615$, above the GW170817 bound, so BSk22 EMSG alone cannot satisfy this bound and at
least about $1\%$ of DM is needed. We impose this condition in the Bayesian analysis of Sec.~\ref{sec:bayes}.

\subsection{Extra gravity from EMSG and the DM core}
\label{sec:res_profiles}
\begin{figure*}
\includegraphics[width=0.92\textwidth]{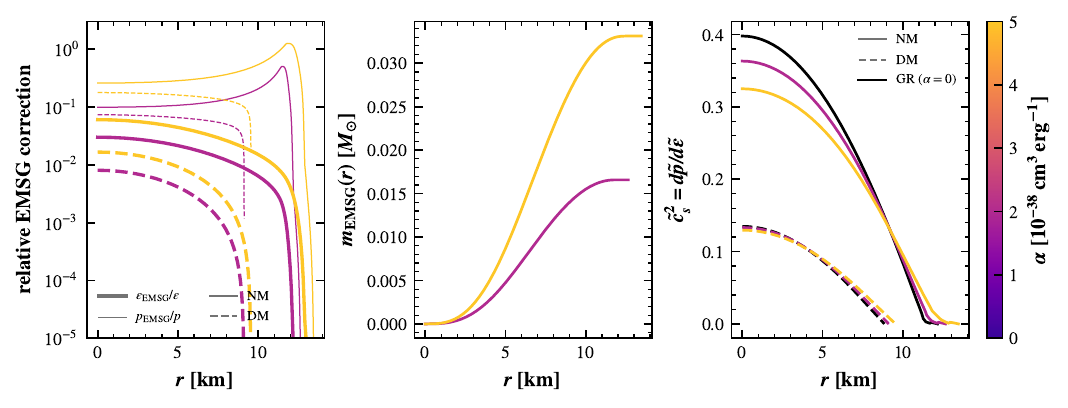}
\caption{EMSG corrections inside a $1.4\,\Msun$ star with $\fdm=10\%$, for $\alpha=2$ and
$5\times10^{-38}\,\cmerg$ (colours as in the colour bar) and, in the right panel, GR (black). Left: relative corrections
$\epsilon_{\rm EMSG}/\epsilon$ (thick lines) and $p_{\rm EMSG}/p$ (thin lines) for NM (solid) and DM (dashed). Middle:
EMSG contribution to the mass function, $m_{\rm EMSG}(r)=m(r)-\int_0^r4\pi r'^2\sum_X\epsilon_X\,dr'$. Right: effective
squared sound speed for NM (solid) and DM (dashed).}
\label{fig:profiles}
\end{figure*}

Is the additional gravitating energy of EMSG a favourable background for DM? Fig.~\ref{fig:profiles} shows the
EMSG corrections inside a $1.4\,\Msun$ star with $\fdm=10\%$, the largest fraction considered. The EMSG mass
$m_{\rm EMSG}(r)$ [Eq.~\eqref{eq:Memsg}] is concentrated in the core and reaches $0.017$ and $0.033\,\Msun$ for
$\alpha=2$ and $5\times10^{-38}\,\cmerg$, i.e., $1.2$ and $2.4\%$ of the stellar mass; along all sequences
$M_{\rm EMSG}/M\le2.4\%$ at $1.4\,\Msun$. The EMSG pressure, by contrast, is $26\%$ of the matter pressure at the
centre for $\alpha=5\times10^{-38}\,\cmerg$ and exceeds it near the crust-core transition. The net effect at fixed
mass is a less compact star: for $\alpha=5\times10^{-38}\,\cmerg$ the central NM density of the
$1.4\,\Msun$ star drops from $8.2\times10^{14}$ to $6.7\times10^{14}\,\mathrm{g\,cm^{-3}}$, the compactness from
$0.170$ to $0.154$, and the central value of the metric function from $\nu_c=-0.920$ to $-0.848$. The DM core
responds in the same way: at fixed $M_\DM=0.14\,\Msun$ its radius grows from $8.85$ to $9.54\,\mathrm{km}$ and its
central density drops from $3.2\times10^{14}$ to $2.5\times10^{14}\,\mathrm{g\,cm^{-3}}$. The same trend holds for
every $\fdm$ (Table~\ref{tab:summary}). The extra gravity of EMSG is therefore real but subdominant; for $\alpha>0$ the
potential well that hosts the DM becomes shallower, not deeper. At fixed central densities, on the other hand,
$\alpha>0$ produces a heavier star: with the central densities of the GR $1.4\,\Msun$, $\fdm=10\%$ star,
$\alpha=5\times10^{-38}\,\cmerg$ gives $M=1.62\,\Msun$ and $R=13.17\,\mathrm{km}$, and the same DM central density
holds $8\%$ more DM mass, $0.152$ instead of $0.140\,\Msun$.

\subsection{Radial modes}
\label{sec:res_modes}
\begin{figure*}
\includegraphics[width=0.92\textwidth]{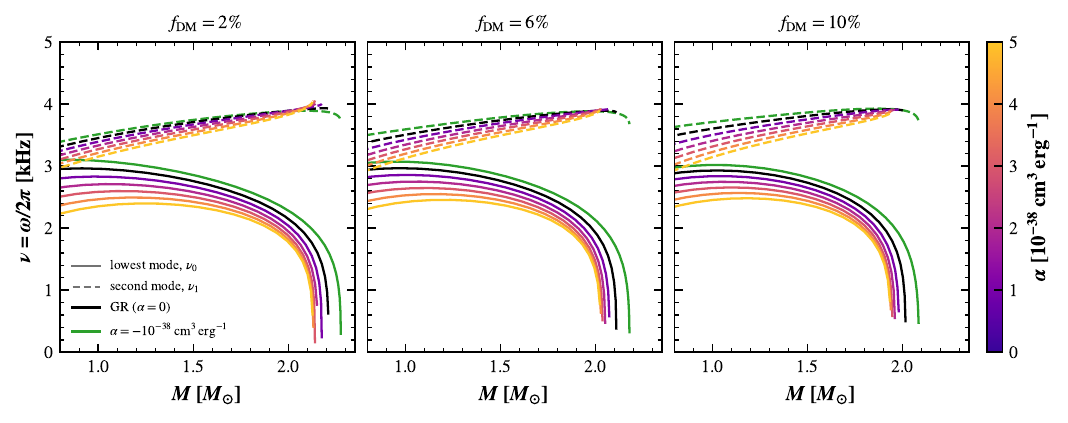}
\caption{Two lowest radial eigenfrequencies along the stable branch for $\fdm=2$, $6$ and $10\%$: lowest mode
$\nu_0$ (solid) and second mode $\nu_1$ (dashed). For $M\gtrsim1.1\,\Msun$ the lowest mode is NM dominated and the
second is DM dominated. Line colours give $\alpha$ (colour bar); black: GR; green: $\alpha=-10^{-38}\,\cmerg$.}
\label{fig:modes}
\end{figure*}

The radial spectrum of a DANS contains two families of modes \cite{Leung2012,Kain2021b}: modes in which most of
the kinetic energy is carried by NM, and modes in which it is carried by DM. We classify each mode by the
fraction of its kinetic energy, $E_X\propto\int a_Xe^{(3\lambda-\nu)/2}r^4\zeta_X^2dr$, carried by each fluid.
Fig.~\ref{fig:modes} shows the two lowest eigenfrequencies along the stable branch. For $M\gtrsim1.1\,\Msun$ the
lowest mode is NM dominated and the second DM dominated; at lower masses and $\fdm\ge6\%$ the two frequencies
approach each other and exchange their character in an avoided crossing. The lowest frequency goes to zero at the
onset of instability, while the second stays at $3.8$--$4.0\,\mathrm{kHz}$: for $\fdm\le10\%$ the instability is
carried by the NM. 

For a $1.4\,\Msun$ star (Fig.~\ref{fig:fdm} and Table~\ref{tab:summary}), the NM-dominated fundamental frequency
is almost independent of $\fdm$ in GR ($2.79$--$2.83\,\mathrm{kHz}$) but decreases strongly with $\alpha$: by $16\%$,
to $2.34\,\mathrm{kHz}$, without DM and by $13\%$, to $2.43\,\mathrm{kHz}$, at $\fdm=10\%$ for
$\alpha=5\times10^{-38}\,\cmerg$. The DM-dominated frequency increases with $\fdm$, from $3.67$ to
$3.77\,\mathrm{kHz}$ in GR between $2$ and $10\%$, because the DM core becomes denser, and decreases with $\alpha$ by
only $6$--$8\%$. The two fundamental frequencies thus respond differently to DM and to EMSG, which is what is needed
to separate the two effects.

The reason is that the two modes live in different parts of the star. The NM-dominated mode is an oscillation
of the whole star, and its frequency follows the mean density, $\nu\propto(M/R^3)^{1/2}$. EMSG acts mainly on
the dense nuclear matter. For $\alpha=5\times10^{-38}\,\cmerg$ a $1.4\,\Msun$ star without DM grows from $13.04$
to $14.55\,\mathrm{km}$, its mean density drops, and this rule predicts a $15\%$ lower frequency, close to the
$16\%$ we find. The DM-dominated mode is instead an oscillation of the DM core, which carries $75$--$98\%$ of
its kinetic energy. The DM is much less dense than the nuclear matter, so EMSG hardly changes its equation of
state. The core only expands by $7$--$8\%$, because the nuclear matter around it becomes less dense and squeezes
it less, and the DM frequency falls by about the same amount.
\\
Adding DM has a different effect. The DM core becomes denser and stiffer, so $\nu_\DM$ goes up. The
NM-dominated frequency stays almost constant, although the star becomes smaller ($12.15\,\mathrm{km}$ at
$\fdm=10\%$). This is because the DM core moves together with the nuclear matter in this mode and
carries $24\%$ of its kinetic energy at $\fdm=10\%$. The soft DM adds mass to the oscillation but little
restoring force, and this cancels the effect of the smaller radius.

\begin{figure*}
\includegraphics[width=0.92\textwidth]{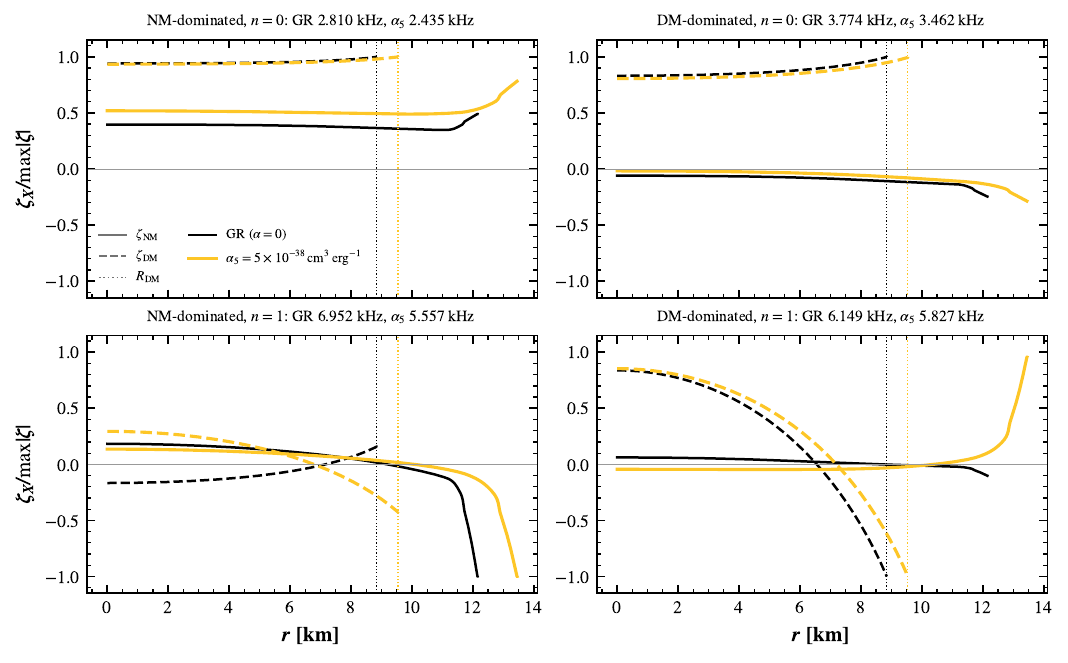}
\caption{Eigenfunctions $\zeta_X=\xi_X/r$ of the four lowest radial modes of a $1.4\,\Msun$ star with
$\fdm=10\%$, normalized to $\max|\zeta|=1$ and grouped by dominant fluid and number of nodes. Solid: $\zeta_\NM$;
dashed: $\zeta_\DM$. Black: GR; yellow: $\alpha=5\times10^{-38}\,\cmerg$ ($\alpha_5$). Vertical dotted lines: DM core
radius, in the same colours.}
\label{fig:eigen}
\end{figure*}

Fig.~\ref{fig:eigen} shows the eigenfunctions of the four lowest modes of the $1.4\,\Msun$, $\fdm=10\%$ star.
In the NM-dominated fundamental mode the two fluids move in phase with nearly homologous displacement; in the
DM-dominated fundamental mode the NM moves in antiphase with small amplitude. At $\fdm=10\%$ the modes are
noticeably mixed: the DM carries $24\%$ of the kinetic energy of the NM-dominated fundamental mode in GR and $15\%$
for $\alpha=5\times10^{-38}\,\cmerg$, because EMSG lowers the NM frequency more than the DM frequency and so
separates them. For the first overtones the opposite happens: for $\alpha=5\times10^{-38}\,\cmerg$ the NM overtone
($5.56\,\mathrm{kHz}$) moves below the DM overtone ($5.83\,\mathrm{kHz}$) and both become strongly mixed
($E_\NM/E=0.79$ and $E_\DM/E=0.79$). Each overtone has one node in its dominant fluid.

\subsection{Stability boundary}
\label{sec:res_crit}
\begin{figure*}
\includegraphics[width=0.92\textwidth]{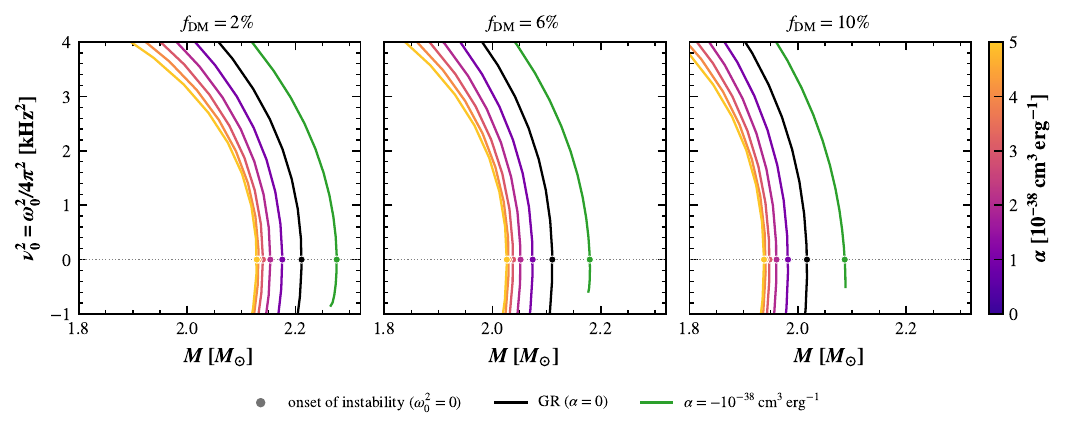}
\caption{Squared frequency $\nu_0^2=\omega_0^2/4\pi^2$ of the fundamental radial mode near the maximum mass for
$\fdm=2$, $6$ and $10\%$. Line colours give $\alpha$ (colour bar); black: GR; green: $\alpha=-10^{-38}\,\cmerg$. Dots
mark the onset of instability, $\omega_0^2=0$ (grey dotted line), which coincides with the maximum mass to within
$1.4\times10^{-4}\,\Msun$ for $\alpha\ge0$ and $1.3\times10^{-3}\,\Msun$ for $\alpha=-10^{-38}\,\cmerg$.}
\label{fig:w0}
\end{figure*}

Fig.~\ref{fig:w0} shows $\omega_0^2$ along the sequences of fixed $\fdm$. The onset of instability moves to lower
mass as $\alpha$ or $\fdm$ grows (Table~\ref{tab:summary}). In GR and for $\alpha>0$, $\omega_0^2$ changes sign within
$1.4\times10^{-4}\,\Msun$ of the maximum mass for all $\fdm\le10\%$. The onset precedes the maximum, and the gap grows
with $\fdm$: at $\fdm=10\%$ it is $\Delta\log_{10}\rho_{c,\NM}=0.009$ in GR and $0.077$ for $\alpha=-10^{-38}\,\cmerg$,
where the masses differ by $1.3\times10^{-3}\,\Msun$. The maximum-mass criterion therefore remains an excellent
approximation for the mass, but not for the central density, of the last stable star.

\begin{figure*}
\includegraphics[width=0.92\textwidth]{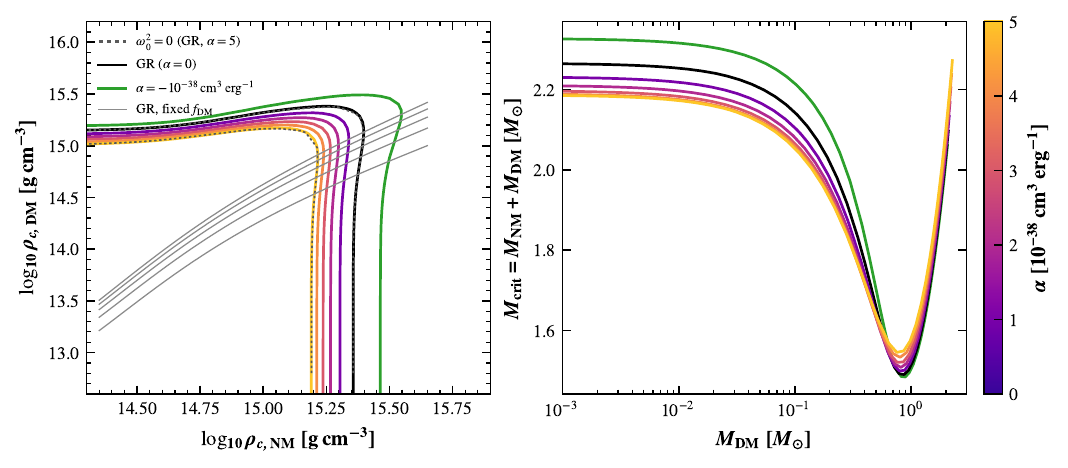}
\caption{Left: critical curves $\mathcal{D}=0$ [Eq.~\eqref{eq:critical}] in the plane of central densities
(solid); stable stars lie below and to the left of each curve. Dark grey dotted: $\omega_0^2=0$ from the pulsation
equations for GR and $\alpha=5\times10^{-38}\,\cmerg$. Thin grey solid: GR sequences with $\fdm=2$, $4$, $6$, $8$ and
$10\%$ (bottom to top). Right: total mass on the critical curve as a function of the DM mass. Line colours give
$\alpha$ (colour bar); black: GR; green: $\alpha=-10^{-38}\,\cmerg$.}
\label{fig:crit}
\end{figure*}

The full stability boundary is shown in Fig.~\ref{fig:crit}. In the $(\rho_{c,\NM},\rho_{c,\DM})$ plane it has
two branches. The nearly vertical branch, at $\rho_{c,\NM}\simeq2.3\times10^{15}\,\mathrm{g\,cm^{-3}}$ in GR, is the
collapse of the NM; the nearly horizontal branch, at $\rho_{c,\DM}\simeq1.7\times10^{15}\,\mathrm{g\,cm^{-3}}$ in GR,
is the collapse of the DM core. All sequences with $\fdm\le10\%$ leave the stable region through the NM branch.
Positive $\alpha$ moves the NM branch to lower central density, from $\log_{10}\rho_{c,\NM}=15.36$ to $15.19$ at
small DM content, and the DM branch from $\log_{10}\rho_{c,\DM}=15.24$ to $15.11$ (both at
$\rho_{c,\NM}=6\times10^{14}\,\mathrm{g\,cm^{-3}}$). The zero of $\omega_0^2$ obtained from the pulsation equations lies
on the critical curve~\eqref{eq:critical} for both GR and $\alpha=5\times10^{-38}\,\cmerg$. In terms of masses (right
panel), the largest stable total mass decreases with $M_\DM$ until $M_\DM\simeq0.8\,\Msun$, where it reaches its
minimum of $1.49\,\Msun$ in GR, and then rises along DM-dominated configurations. EMSG with $\alpha>0$ lowers the
boundary by up to $0.08\,\Msun$ when the star is NM dominated, but raises its minimum, to $1.55\,\Msun$ at
$M_\DM=0.76\,\Msun$ for $\alpha=5\times10^{-38}\,\cmerg$, in the DM-dominated region.

\begin{figure}
\includegraphics[width=\columnwidth]{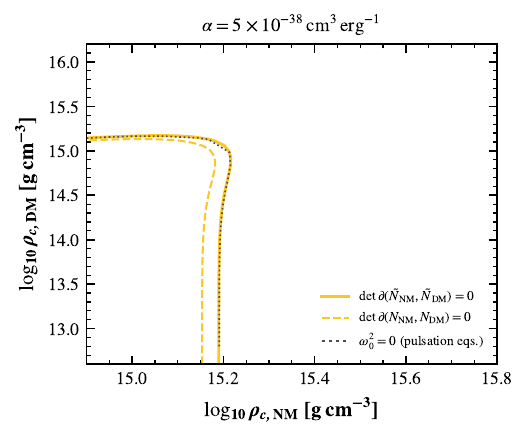}
\caption{Critical curves for $\alpha=5\times10^{-38}\,\cmerg$ (yellow, as in the colour bar of the other
figures) obtained with the effective particle numbers $\Nt_X$ (solid) and with the physical particle numbers $N_X$
(dashed), compared with $\omega_0^2=0$ from the pulsation equations (dark grey dotted).}
\label{fig:Neff}
\end{figure}

Fig.~\ref{fig:Neff} demonstrates the role of the effective particle numbers. For
$\alpha=5\times10^{-38}\,\cmerg$, the Jacobian criterion built with the physical numbers $N_X$ places the NM branch
at $\log_{10}\rho_{c,\NM}\simeq15.15$, while the pulsation equations give $15.19$, in agreement with the criterion
built with $\Nt_X$. Using the physical particle numbers in EMSG would therefore misplace the stability boundary.

\subsection{Accumulation of DM}
\label{sec:res_acc}
\begin{figure*}
\includegraphics[width=0.92\textwidth]{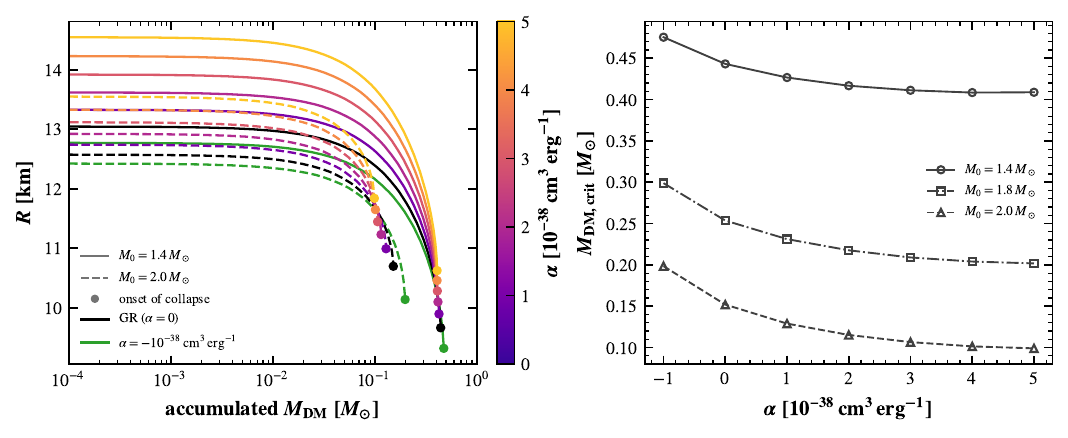}
\caption{Accumulation of DM at fixed effective NM particle number. Left: radius as a function of the accumulated
DM mass, for stars that have $M_0=1.4\,\Msun$ (solid) and $2.0\,\Msun$ (dashed) before any DM is added; dots mark the
onset of collapse. Line colours give $\alpha$ (colour bar); black: GR; green: $\alpha=-10^{-38}\,\cmerg$. Right: DM
mass at the onset of collapse as a function of $\alpha$ for $M_0=1.4\,\Msun$ (solid, circles), $1.8\,\Msun$
(dash-dotted, squares) and $2.0\,\Msun$ (dashed, triangles).}
\label{fig:acc}
\end{figure*}

DM captured by a neutron star adds to $\Nt_\DM$ while $\Nt_\NM$ stays fixed. A star that accumulates DM therefore
moves along a curve of constant $\Nt_\NM$ in the plane of central densities until it reaches the critical curve
and collapses. Fig.~\ref{fig:acc} follows two such tracks for each $\alpha$, starting from DM-free stars of
$1.4$ and $2.0\,\Msun$, and Table~\ref{tab:acc} lists the DM mass at the onset of collapse.
As DM accumulates, the radius first stays nearly constant and then shrinks rapidly once
$M_\DM\gtrsim0.05\,\Msun$; the star collapses when the accumulated mass reaches $M_{\DM,\rm crit}$, which coincides
with the largest DM mass reachable along the track. For a star that starts at $1.4\,\Msun$,
$M_{\DM,\rm crit}=0.443\,\Msun$ in GR, $0.409\,\Msun$ for $\alpha=5\times10^{-38}\,\cmerg$ and $0.475\,\Msun$ for
$\alpha=-10^{-38}\,\cmerg$. For a star that starts at $2.0\,\Msun$ the corresponding values are $0.152$, $0.099$ and
$0.199\,\Msun$. Positive $\alpha$ therefore reduces the amount of DM a neutron star can hold before it
collapses, by $8\%$ for the light star and by $35\%$ for the heavy one, and negative $\alpha$ increases it. The
reduction saturates for $\alpha\gtrsim4\times10^{-38}\,\cmerg$, as does the decrease of $M_{\max}$. The values are
obtained by interpolation on the grid of Fig.~\ref{fig:crit} and are accurate to about $1\%$. In terms of the DM
fraction, a heavy star ($M_0=2.0\,\Msun$) collapses at $f_{\DM,\rm crit}=7.3\%$ in GR and at $4.8\%$ for
$\alpha=5\times10^{-38}\,\cmerg$, i.e., inside the range of fractions studied above, whereas a light star
($M_0=1.4\,\Msun$) remains stable up to $f_{\DM,\rm crit}\simeq24$--$27\%$.

The answer to the question posed in Sec.~\ref{sec:res_profiles} is therefore negative for $\alpha>0$. The extra
gravitating energy of EMSG does increase the DM mass held by a core of given central density (by $8\%$ for
$\alpha=5\times10^{-38}\,\cmerg$), but this is outweighed by the softening of the inner core, which lowers the
collapse threshold.

These stars are all stable. The star with $\alpha=5\times10^{-38}\,\cmerg$ and the same central densities as
the GR star ($1.4\,\Msun$, $\fdm=10\%$) has $M=1.62\,\Msun$ and $M_\DM=0.152\,\Msun$. Its lowest radial mode
has $\nu_0=2.28\,\mathrm{kHz}$, so $\omega_0^2>0$. We also checked the stars along the accumulation tracks:
$\omega_0^2$ stays positive while DM is added and becomes zero at $M_{\DM,\rm crit}$, within $1\%$ of the value
from the critical curve. The mode that becomes unstable is the one dominated by nuclear matter. The star
therefore collapses because its nuclear matter can no longer carry the extra weight of the DM, not because the
DM core itself becomes unstable.

\begin{table}
\caption{DM mass that a star of fixed NM content can accumulate before it becomes unstable. $M_0$: mass of the
DM-free star; $M_{\DM,\rm crit}$, $f_{\DM,\rm crit}$, $M_{\rm crit}$, $R_{\rm crit}$: DM mass, DM fraction, total mass
and radius at the onset of instability. $\alpha$ in $10^{-38}\,\cmerg$.}
\label{tab:acc}
\begin{ruledtabular}
\begin{tabular}{rccccc}
$\alpha$ & $M_0\,[\Msun]$ & $M_{\DM,\rm crit}\,[\Msun]$ & $f_{\DM,\rm crit}$ & $M_{\rm crit}\,[\Msun]$ &
$R_{\rm crit}\,[\mathrm{km}]$\\
\hline
$-1$ & 1.4 & 0.475 & 0.274 & 1.734 & 9.32\\
$-1$ & 1.8 & 0.299 & 0.152 & 1.971 & 9.87\\
$-1$ & 2.0 & 0.199 & 0.095 & 2.099 & 10.14\\
$0$ & 1.4 & 0.443 & 0.258 & 1.719 & 9.66\\
$0$ & 1.8 & 0.254 & 0.130 & 1.951 & 10.37\\
$0$ & 2.0 & 0.152 & 0.073 & 2.079 & 10.70\\
$1$ & 1.4 & 0.427 & 0.249 & 1.712 & 9.90\\
$1$ & 1.8 & 0.231 & 0.119 & 1.940 & 10.65\\
$1$ & 2.0 & 0.129 & 0.062 & 2.068 & 10.99\\
$2$ & 1.4 & 0.417 & 0.244 & 1.708 & 10.10\\
$2$ & 1.8 & 0.218 & 0.113 & 1.934 & 10.88\\
$2$ & 2.0 & 0.115 & 0.056 & 2.061 & 11.23\\
$3$ & 1.4 & 0.411 & 0.241 & 1.707 & 10.28\\
$3$ & 1.8 & 0.209 & 0.108 & 1.931 & 11.09\\
$3$ & 2.0 & 0.107 & 0.052 & 2.058 & 11.45\\
$4$ & 1.4 & 0.408 & 0.239 & 1.708 & 10.46\\
$4$ & 1.8 & 0.204 & 0.106 & 1.928 & 11.28\\
$4$ & 2.0 & 0.101 & 0.049 & 2.056 & 11.65\\
$5$ & 1.4 & 0.409 & 0.239 & 1.711 & 10.63\\
$5$ & 1.8 & 0.202 & 0.105 & 1.927 & 11.46\\
$5$ & 2.0 & 0.099 & 0.048 & 2.054 & 11.84\\

\end{tabular}
\end{ruledtabular}
\end{table}

% ==========================================================================================
\section[Bayesian constraints on alpha and the DM fraction]{Bayesian constraints on \texorpdfstring{$\alpha$}{alpha} and the DM fraction}
\label{sec:bayes}
% ==========================================================================================
The results of Sec.~\ref{sec:res_mr} show that DM and EMSG pull $R$, $\Lambda$ and $M_{\max}$ in different
directions. In this section we combine the available observations in a Bayesian analysis to find which values
of $\alpha$ and $\fdm$ are preferred. The EoS of NM (BSk22) and the DM microphysics
($m_\chi=1\,\mathrm{GeV}$, $y=10$) are kept fixed, so all constraints below are conditional on them.

\subsection{Method}
\label{sec:bayes_method}
The parameters are $\bm\theta=(\alpha,\fdm)$, with $\fdm$ assumed to be the same in all observed stars. Each
observed star also has a mass $M_i$, which we treat as a nuisance parameter with a uniform prior on the stable
branch, $M_i\in[M_{\rm lo},M_{\rm on}(\bm\theta)]$, where $M_{\rm lo}=1\,\Msun$ and $M_{\rm on}$ is the mass at the
onset of radial instability found in Sec.~\ref{sec:res_crit}. Marginalizing over $M_i$ gives the hierarchical
likelihood \cite{Raaijmakers2019,Raaijmakers2021}
\begin{equation}
\mathcal{L}(\bm\theta)=\prod_i\frac{1}{M_{\rm on}-M_{\rm lo}}\int_{M_{\rm lo}}^{M_{\rm on}}
p_i\bigl(M,R(M;\bm\theta)\bigr)\,dM
\label{eq:like_nicer}
\end{equation}
for the NICER sources, where $p_i(M,R)$ is the posterior density of source $i$ and $R(M;\bm\theta)$ the mass-radius
relation of the stable branch. The radio mass of PSR J0348+0432, which has no NICER measurement, enters in the same way with $p_i$ replaced by a Gaussian in
$M$. {\rev } For GW170817 we fix the source-frame chirp mass to $\mathcal{M}=1.186\,\Msun$ \cite{Abbott2019PRX}, write
$m_{1,2}$ in terms of the mass ratio $q=m_2/m_1$, and use
\begin{equation}
\mathcal{L}_{\rm GW}(\bm\theta)=\frac{1}{(1-q_{\min})(M_{\rm on}-M_{\rm lo})^{2}}\int_{q_{\min}}^1
p_{\tilde\Lambda}\bigl(\tilde\Lambda(q;\bm\theta)\bigr)\,dq,
\label{eq:like_gw}
\end{equation}
with $\tilde\Lambda=\frac{16}{13}[(m_1+12m_2)m_1^4\Lambda_1+(m_2+12m_1)m_2^4\Lambda_2]/(m_1+m_2)^5$,
$\Lambda_{1,2}=\Lambda(m_{1,2};\bm\theta)$, $q_{\min}=0.73$, and $p_{\tilde\Lambda}=0$ if $m_1>M_{\rm on}$.

A published posterior can be used as a likelihood only after the prior of the original analysis is removed.
For PSR J0030+0451 this prior was flat in $M$ and $R$ \cite{Riley2019,Raaijmakers2019}, so the posterior is
proportional to the likelihood. For PSR J0740+6620 and PSR J0437$-$4715 the mass prior came from radio timing mass constraints and the
radius prior was flat \cite{Salmi2024,Choudhury2024}. Their posteriors therefore already contain the radio mass
measurement. In Eq.~\eqref{eq:like_nicer} these two pulsars enter only through $p_i$, their published
posterior in $(M,R)$, which is proportional to the X-ray likelihood times the radio-timing mass measurement; unlike
PSR J0348+0432, they get no separate Gaussian factor in $M$, so each radio mass is counted only once.  The GW170817 interval of Ref.~\cite{Abbott2019PRX} is quoted for a
flat prior in $\tilde\Lambda$, so $p_{\tilde\Lambda}$ is also proportional to the likelihood. All stars, including the
two components of GW170817, have the same mass prior, uniform between $M_{\rm lo}$ and $M_{\rm on}$, which gives the
factor $(M_{\rm on}-M_{\rm lo})^{-2}$ in Eq.~\eqref{eq:like_gw}. This factor changes the posterior very little, but it
enters the evidence, so it must be included in the same way for every model.

The posterior densities were approximated as follows (details in Appendix~\ref{app:like}). For PSR J0030+0451 and
PSR J0740+6620 we use bivariate Gaussians in $(R,M)$ whose $90\%$ contours have the same area moments as the
published $90\%$ credible regions used in Fig.~\ref{fig:mr}; the J0030 region corresponds to the model of
the Amsterdam group with two single-temperature hot spots, one of them protruding (ST+PST) \cite{Riley2019}, and for J0740 we use the Amsterdam analysis \cite{Salmi2024} in the baseline and
the Illinois-Maryland analysis \cite{Miller2021} as a check. For PSR J0437$-$4715 we use
$M=1.418\pm0.037\,\Msun$ and $R=11.36^{+0.95}_{-0.63}\,\mathrm{km}$ \cite{Choudhury2024}, for PSR J0348+0432
$M=2.01\pm0.04\,\Msun$ \cite{Antoniadis2013}, and for GW170817 a log-normal $p_{\tilde\Lambda}$ with median $300$ and
symmetric $90\%$ interval $110$--$800$ \cite{Abbott2019PRX}. The priors are uniform,
$\alpha\in[-1,10]\times10^{-38}\,\cmerg$, the full range allowed by Ref.~\cite{Akarsu2018}, and $\fdm\in[0,10\%]$. Within this range we keep only causal values, $\alpha\ge\alpha_c(\fdm)$, for which the effective sound speed stays
below the speed of light in every stable star (Sec.~\ref{sec:res_mr}); $\alpha_c$ rises from about $-0.3$ without DM
to $-0.1\times10^{-38}\,\cmerg$ at $\fdm=10\%$.

Each likelihood evaluation needs $M$, $R$ and $\Lambda$ along the stable branch for arbitrary $\bm\theta$. Solving
the equilibrium equations at every call is too slow, so we interpolate the sequences of Sec.~\ref{sec:results},
extended by two further values of $\alpha$ to cover the prior, i.e., on the grid
$\alpha\in\{-1,0,1,2,3,4,5,7.5,10\}\times10^{-38}\,\cmerg$ and $\fdm\in\{0,2,4,6,8,10\}\%$, with
tensor-product cubic splines in $(\alpha,\fdm)$ at fixed central NM density; the onset of instability is
interpolated in the same way. Compared with sequences computed directly at four off-grid points, the interpolation
reproduces $R_{1.4}$ to $0.002\,\mathrm{km}$, $\Lambda_{1.4}$ to $0.1\%$ and $M_{\rm on}$ to $0.001\,\Msun$ (Appendix~\ref{app:like}),
well below the observational uncertainties.

The posterior is sampled with the nested sampler dynesty \cite{Speagle2020,Koposov2022,Skilling2006} through
Bilby \cite{Ashton2019,RomeroShaw2020}, with $1000$ live points and a stopping criterion $\Delta\ln Z<0.05$. Nested sampling
also returns the evidence $Z$, which we use to compare four models: GR without DM ($\alpha=\fdm=0$), GR with DM,
EMSG without DM, and EMSG with DM. We consider three combinations of data: the two NICER sources (``NICER''), NICER
together with GW170817 and PSR J0348+0432 (``NICER+GW+J0348''), and all of the above together with PSR J0437$-$4715
(``All'').

\subsection{Results}
\label{sec:bayes_results}
\begin{figure*}
\includegraphics[width=0.85\textwidth]{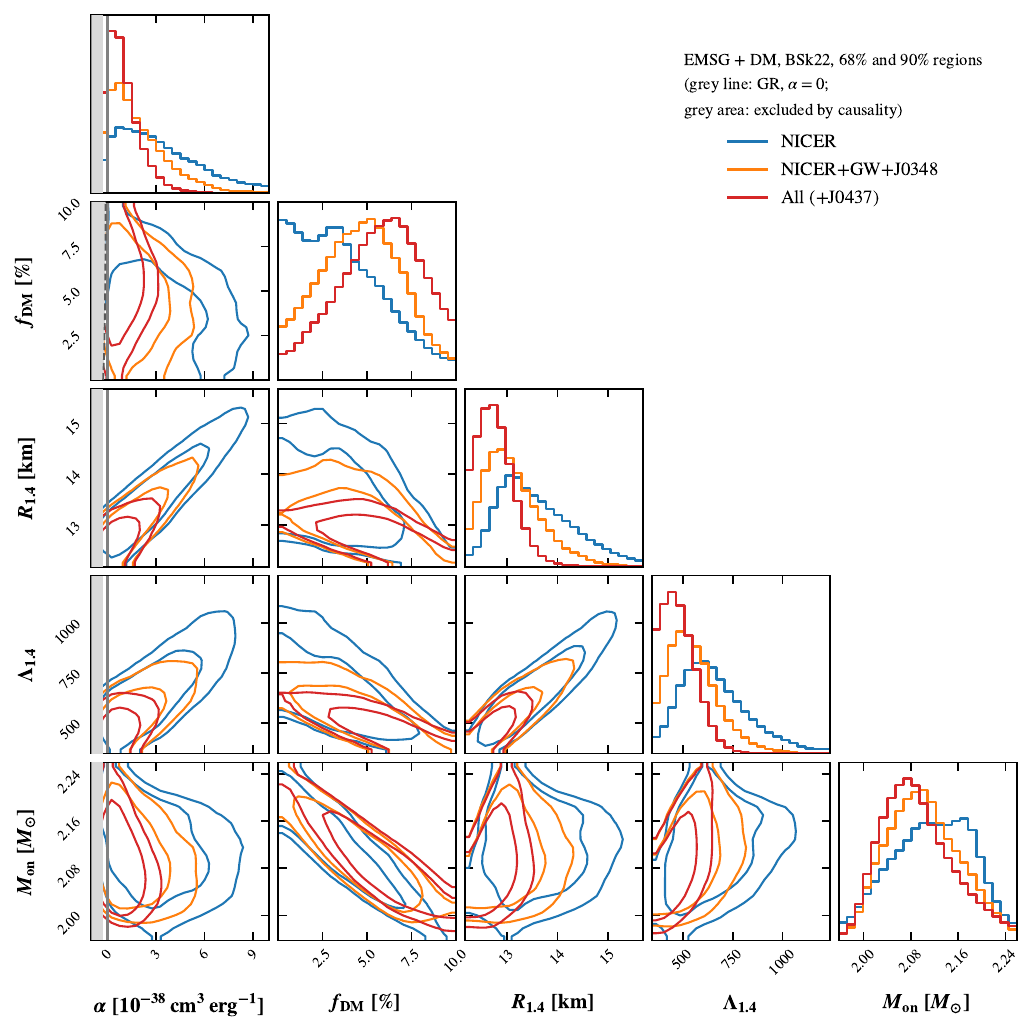}
\caption{Posterior distributions of $\alpha$ and $\fdm$, and of the derived $R_{1.4}$, $\Lambda_{1.4}$ and
$M_{\rm on}$, for three combinations of data: NICER (blue), NICER+GW+J0348 (orange) and All, including PSR
J0437$-$4715 (red). Contours enclose $68\%$ and $90\%$ of the posterior; the vertical grey line marks GR ($\alpha=0$).
The priors are uniform in $\alpha\in[-1,10]\times10^{-38}\,\cmerg$ and $\fdm\in[0,10\%]$, restricted to
$\alpha\ge\alpha_c(\fdm)$; grey: region excluded by causality (dashed line: $\alpha=\alpha_c$); BSk22 and the DM
microphysics are fixed.}
\label{fig:corner}
\end{figure*}

Fig.~\ref{fig:corner} shows the posteriors and Table~\ref{tab:bayes} summarizes them. The NICER sources alone
constrain the model only weakly. Their broad radius posteriors allow $R_{1.4}$ between $12.4$ and $15\,\mathrm{km}$,
which gives the one-sided bound $\alpha<7.9\times10^{-38}\,\cmerg$($95\%$) and leaves $\fdm$ essentially at its
prior. Adding GW170817 and PSR J0348+0432 removes most of the large-radius, large-$\Lambda$ region and lowers the bound
to $\alpha<5.3\times10^{-38}\,\cmerg$. With PSR J0437$-$4715, whose radius is $11.36^{+0.95}_{-0.63}\,\mathrm{km}$, the
posterior moves further towards compact stars:
\begin{equation}
\begin{split}
\alpha&< 2.7\times10^{-38}\,\cmerg\ \ (95\%),\\
\fdm&= 5.8^{+3.3}_{-4.2}\%\ \ (90\%),
\end{split}
\end{equation}
with $R_{1.4}=12.73^{+0.66}_{-0.43}\,\mathrm{km}$, $\Lambda_{1.4}=467^{+156}_{-98}$ and $M_{\rm on}=2.08^{+0.12}_{-0.07}\,\Msun$. The lower end of the $\alpha$ posterior is set by causality: the
likelihood is largest at the causal limit, and the data alone would allow more negative values, which soften the
star. The upper bound is almost four times stronger than the bound $\alpha<10^{-37}\,\cmerg$ obtained from
neutron-star masses and radii in Ref.~\cite{Akarsu2018}, but it holds only for BSk22 and the present DM model.

Two features of the posterior follow directly from Sec.~\ref{sec:res_mr}. First, $\alpha$ and $\fdm$ are nearly
uncorrelated (correlation coefficient $-0.08$ for ``All''), although DM and EMSG are degenerate in $R_{1.4}$. The
radius measurements favour combinations with $\alpha\simeq0.35\,(\fdm/1\%)\times10^{-38}\,\cmerg$, but both
parameters lower the maximum mass, and the requirement $M_{\rm on}\gtrsim2\,\Msun$ from PSR J0348+0432 and PSR
J0740+6620 penalizes large values of both. The two effects largely cancel. Second, $\fdm$ is bounded from above by the
prior: the posterior is still nonzero at $\fdm=10\%$, where $M_{\rm on}$ approaches $2\,\Msun$ for $\alpha\ge0$.
Replacing the Amsterdam analysis of PSR J0740+6620 by the Illinois-Maryland analysis changes the results by much
less than their uncertainties (last row of Table~\ref{tab:bayes}).

\begin{figure}
\includegraphics[width=\columnwidth]{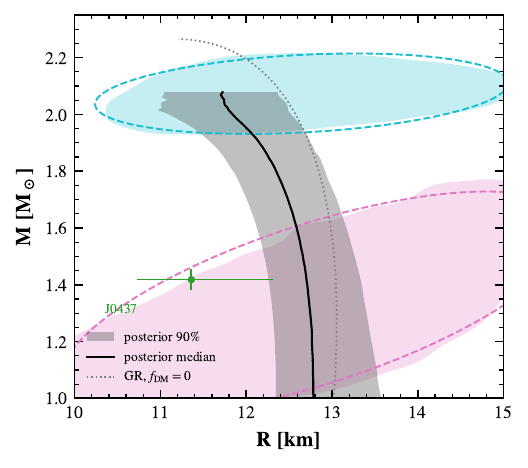}
\caption{Posterior-predictive mass-radius relation for the ``All'' data set of Fig.~\ref{fig:corner}: median (black solid) and $90\%$ band (grey). Shaded regions: $90\%$ credible regions of PSR
J0030+0451 (pink) and PSR J0740+6620 (cyan); dashed lines of the same colours: $90\%$ contours of the Gaussian
approximations used in the likelihood. Green point with error bars: PSR J0437$-$4715. Grey dotted: GR without DM.}
\label{fig:postMR}
\end{figure}

The evidence shows how strongly the data prefer each model. Relative to GR without DM, GR with DM has
$\ln B=1.62$, i.e., a Bayes factor of about $5$, which is positive but not strong evidence on the scale of
Ref.~\cite{Kass1995}. EMSG without DM is disfavoured, $\ln B=-1.94$, and EMSG with DM is indistinguishable from GR
without DM, $\ln B=-0.32$. The data therefore give no support for $\alpha\ne0$: the extra freedom of EMSG is
penalized by the Occam factor of the evidence, and the only direction in which it could improve the fit, $\alpha<0$,
is closed by causality. The mild preference for DM should not be read as evidence for DM in neutron stars.
DM-free BSk22 stars have $R_{1.4}=13.04\,\mathrm{km}$ and $\Lambda_{1.4}=630$, slightly larger than GW170817 and PSR
J0437$-$4715 prefer, and a few percent of DM is simply the only softening available in the present model. With a
softer nuclear EoS, or with the nuclear EoS marginalized over, this preference is
expected to weaken. The posterior-predictive mass-radius relation (Fig.~\ref{fig:postMR}) lies between the radii
of PSR J0437$-$4715 and PSR J0030+0451 at $1.4\,\Msun$ and passes through the $90\%$ region of PSR J0740+6620.

The evidence also depends on the prior assumed for the stellar masses. If, instead of a uniform distribution in
mass, we take a prior uniform in the logarithm of the central density, as in Ref.~\cite{Raaijmakers2019}, the
preference for DM in GR grows from $\ln B=1.6$ to $3.2$. This prior puts more weight close to the maximum mass, and
DM brings the maximum mass closer to the masses of the heavy pulsars. The Bayes factor of EMSG against GR, with or
without DM, stays between $-1.6$ and $-2.0$ for all the choices we tried (Appendix~\ref{app:like}). The conclusion that
the data do not favour $\alpha\ne0$ is therefore robust, while the size of the preference for DM depends on the
assumed mass distribution.

\begin{table*}
\caption{Posterior medians and $90\%$ credible intervals for the EMSG+DM model, and log Bayes factors relative to GR
without DM. Positive $\ln B$ favours the model in the column heading. $\alpha$ in $10^{-38}\,\cmerg$. The statistical
uncertainty of $\ln Z$ is about $0.05$.}
\label{tab:bayes}
\begin{ruledtabular}
\begin{tabular}{lcccccccc}
Data & $\alpha$ & $\fdm\,[\%]$ & $R_{1.4}\,[\mathrm{km}]$ & $\Lambda_{1.4}$ & $M_{\rm on}\,[\Msun]$ &
$\ln B_{\rm GR+DM}$ & $\ln B_{\rm EMSG}$ & $\ln B_{\rm EMSG+DM}$\\
\hline
NICER &  $2.65^{+5.20}_{-2.58}$ & $3.3^{+4.7}_{-3.0}$ &  $13.47^{+1.54}_{-0.84}$ & $635^{+369}_{-199}$ & $2.12^{+0.10}_{-0.12}$ & $-0.38$ & $-0.64$ & $-0.93$\\
NICER+GW+J0348 &  $1.34^{+3.95}_{-1.36}$ & $4.7^{+3.6}_{-3.7}$ & $13.01^{+1.17}_{-0.59}$ & $535^{+246}_{-139}$ & $2.10^{+0.11}_{-0.09}$ &  $0.72$ & $-1.26$ & $-0.58$\\
All & $0.62^{+2.12}_{-0.69}$ & $5.8^{+3.3}_{-4.2}$ & $12.73^{+0.66}_{-0.43}$ & $467^{+156}_{-98}$ & $2.08^{+0.12}_{-0.07}$ & $1.62$ & $-1.94$ & $-0.32$\\
All, J0740 (Illinois-Maryland) & $0.70^{+2.21}_{-0.76}$ & $6.3^{+3.0}_{-4.5}$ & $12.70^{+0.69}_{-0.43}$ & $456^{+164}_{-93}$ & $2.07^{+0.12}_{-0.07}$ & -- & -- & --\\

\end{tabular}
\end{ruledtabular}
\end{table*}

% ==========================================================================================
\section{Summary and conclusions}
\label{sec:concl}
% ==========================================================================================
We set out to understand what happens to a neutron star that carries a small dark core when gravity is modified by
an energy-momentum squared term, and in particular whether the extra gravity of EMSG makes such a star a better
host for DM. The answer turned out to be simpler, and in one respect more surprising, than we expected.

The simplification comes from the structure of the theory. If NM and DM interact only through
gravity, each sector couples to the EMSG term through its own energy-momentum tensor, and the star then behaves
exactly like a two-fluid star in GR built from effective fluids with
$\et=\epsilon+\alpha(\epsilon^2+8\epsilon p+3p^2)$ and $\pt=p+\alpha(\epsilon^2+3p^2)$. This equivalence is not limited
to static stars. It gives the equilibrium, tidal and pulsation equations directly, and it tells us which quantities
are conserved: the effective particle numbers $\Nt_X$, not the physical ones, which EMSG does not conserve. The
distinction has practical consequences. A stability criterion built from the physical particle numbers places the
boundary at the wrong central density, while the criterion built from $\Nt_X$ agrees with the vanishing of the
fundamental radial frequency to the accuracy of our numerics, both in GR and in EMSG.

The surprise concerns the role of the extra gravity. For positive $\alpha$ the additional gravitating energy is real
but small, at most $2.4\%$ of the stellar mass in the range we studied. What matters far more is the additional
pressure. Because $p$ is much smaller than $\epsilon$ in NM, the EMSG pressure can exceed the matter
pressure near the crust-core transition and stiffen the outer core, which makes stars of a given mass larger and
more deformable. Deeper inside, the EMSG energy density grows faster than the pressure and softens the inner core,
which lowers the maximum mass. A star of fixed baryon content therefore becomes less compact, its potential well
becomes shallower rather than deeper, and it collapses after accumulating less DM than its counterpart in
GR: a star that starts at $2\,\Msun$ can hold about a third less DM when $\alpha=5\times10^{-38}\,\cmerg$.
In this sense the extra gravity of EMSG with positive $\alpha$ works against DM accumulation, not for it.

DM and EMSG are partly degenerate. A DM fraction $\fdm$ shrinks a $1.4\,\Msun$ star by roughly the
same amount that a coupling $\alpha\simeq0.35\,(\fdm/1\%)\times10^{-38}\,\cmerg$ expands it, so the radius alone
cannot separate the two. The tidal deformability and the maximum mass break the degeneracy: along the family of models that reproduce the
radius of a DM-free GR star, both fall steadily as the DM fraction grows, $\Lambda_{1.4}$ from $630$ to
$453$ and $M_{\max}$ from $2.27$ to $1.94\,\Msun$ at $\fdm=10\%$. The radial spectrum breaks it more cleanly still. EMSG lowers the frequency of the
fundamental mode carried by NM by $13$ to $16\%$ but changes the mode carried by DM by only $6$ to $8\%$, whereas DM raises the frequency of the mode carried by DM and
barely affects the one carried by NM. For DM fractions up to $10\%$
the instability at the maximum mass is always carried by NM, and the maximum of the mass along a sequence
of fixed $\fdm$ remains an excellent guide to the last stable star, although the central density at the onset of
instability is lower than at the maximum by an amount that grows with $\fdm$.

When the model is confronted with NICER, GW170817 and radio pulsar data, the posterior gives
$\alpha<2.7\times10^{-38}\,\cmerg$at $95\%$ credibility and $\fdm=5.8^{+3.3}_{-4.2}\%$, with
$R_{1.4}=12.73^{+0.66}_{-0.43}\,\mathrm{km}$. The evidence offers no support for EMSG: the extra freedom is penalized,
and the only direction in which it could improve the fit, negative $\alpha$, is closed by causality: below $\alpha\simeq-0.3\times10^{-38}\,\cmerg$ the effective sound speed
exceeds the speed of light in the most massive stable stars. The data mildly prefer a few
percent of DM in GR, but we read this as a sign that BSk22 is slightly too stiff for GW170817 and PSR
J0437$-$4715 rather than as evidence for DM in neutron stars. The size of this preference also depends on the
assumed mass distribution of the observed stars.

These conclusions hold for one nuclear EoS, one set of DM parameters, cold matter that remains
on its barotrope during an oscillation, and Gaussian approximations to the observational likelihoods. Each of these
assumptions can be relaxed with the same machinery. Because the problem reduces to GR with effective fluids, nonradial
modes, rotation, bosonic DM and other functions $f(T_{\mu\nu}T^{\mu\nu})$ can all be treated with standard GR
tools, and marginalizing over the nuclear EoS with the full posterior samples of each observation is
the natural next step. The same equivalence also sets a limit on what can be learned: for barotropic matter, EMSG and
GR with a suitably modified EoS predict identical equilibria and oscillations. Separating the two will
require independent knowledge of the nuclear EoS, or observables that are sensitive to the microscopic
particle number, such as the baryonic mass of a star.

\begin{acknowledgments}
ACK acknowledges the Inter-University Centre for Astronomy and Astrophysics (IUCAA), Pune, for
their hospitality during the preparation of this article under IUCAA’s Visitor Programme. This work made use of the open-source Python packages
Bilby~\cite{Ashton2019,RomeroShaw2020} and dynesty~\cite{Speagle2020,Koposov2022} for the Bayesian inference,
corner~\cite{ForemanMackey2016} for the posterior plots, and NumPy~\cite{Harris2020}, SciPy~\cite{Virtanen2020} and
Matplotlib~\cite{Hunter2007} for the numerical calculations and figures. The author is grateful to their developers
for making these tools freely available.
\end{acknowledgments}

% ==========================================================================================
\appendix
% ==========================================================================================
\section{Effective energy-momentum tensor of a perfect fluid in EMSG}
\label{app:theta}
For a general matter Lagrangian, the tensor $\theta_{\mu\nu}$ of Eq.~\eqref{eq:fieldeq} is
\cite{Roshan2016,Akarsu2018}
\begin{equation}
\begin{split}
\theta_{\mu\nu}={}&-2\mathcal{L}_m\left(T_{\mu\nu}-\tfrac12g_{\mu\nu}T\right)-TT_{\mu\nu}+2T_\mu^{\ \sigma}T_{\sigma\nu}\\
&-4T^{\sigma\rho}\frac{\partial^2\mathcal{L}_m}{\partial g^{\mu\nu}\partial g^{\sigma\rho}},
\end{split}
\label{eq:A1}
\end{equation}
where $T=g^{\mu\nu}T_{\mu\nu}$. For a perfect fluid with $\mathcal{L}_m=p$ the last term vanishes. We use
$u_\mu u^\mu=-1$ and $T_{\mu\nu}=(\epsilon+p)u_\mu u_\nu+pg_{\mu\nu}$.

The trace is $T=3p-\epsilon$, and the square of the energy-momentum tensor is
\begin{equation}
T_{\mu\nu}T^{\mu\nu}=(\epsilon+p)^2-2p(\epsilon+p)+4p^2=\epsilon^2+3p^2 .
\end{equation}

The quadratic term in Eq.~\eqref{eq:A1} follows from $u^\sigma u_\sigma=-1$,
\begin{equation}
\begin{split}
T_\mu^{\ \sigma}T_{\sigma\nu}&=\left[-(\epsilon+p)^2+2p(\epsilon+p)\right]u_\mu u_\nu+p^2g_{\mu\nu}\\
&=(p^2-\epsilon^2)u_\mu u_\nu+p^2g_{\mu\nu}.
\end{split}
\end{equation}

When these results are inserted into Eq.~\eqref{eq:A1}, the coefficient of $g_{\mu\nu}$ becomes
$-2p^2+p(3p-\epsilon)-p(3p-\epsilon)+2p^2=0$, and the coefficient of $u_\mu u_\nu$ is
\begin{align}
&-2p(\epsilon+p)-(3p-\epsilon)(\epsilon+p)+2(p^2-\epsilon^2)\nonumber\\
&=(\epsilon+p)(\epsilon-5p)+2(p-\epsilon)(p+\epsilon)=-(\epsilon+p)(\epsilon+3p).
\end{align}
Hence $\theta_{\mu\nu}=-(\epsilon^2+4\epsilon p+3p^2)u_\mu u_\nu$, which is Eq.~\eqref{eq:theta}.

With this $\theta_{\mu\nu}$, the EMSG part of Eq.~\eqref{eq:fieldeq} reads
\begin{equation}
\kappa\alpha\left[(\epsilon^2+3p^2)g_{\mu\nu}+2(\epsilon^2+4\epsilon p+3p^2)u_\mu u_\nu\right].
\end{equation}
Its $u_\mu u_\nu$ projection is $\kappa\alpha[-(\epsilon^2+3p^2)+2(\epsilon^2+4\epsilon p+3p^2)]
=\kappa\alpha(\epsilon^2+8\epsilon p+3p^2)$, and its projection orthogonal to $u^\mu$ is
$\kappa\alpha(\epsilon^2+3p^2)$. Adding $\kappa T_{\mu\nu}$ gives Eqs.~\eqref{eq:Teff}--\eqref{eq:peff}.
The algebra uses only $u_\mu u^\mu=-1$, so the result holds in any spacetime and for any motion of the fluid.

Along the barotrope, with $c_s^2=dp/d\epsilon$, the effective quantities change as
\begin{align}
\frac{d\et}{d\epsilon}&=1+\alpha\left(2\epsilon+8p+8\epsilon c_s^2+6pc_s^2\right),\\
\frac{d\pt}{dp}&=1+2\alpha\epsilon\left(c_s^{-2}+3p/\epsilon\right),
\end{align}
and $\ct^2=(d\pt/d\epsilon)/(d\et/d\epsilon)$ gives Eq.~\eqref{eq:cs2eff}. For $\alpha>0$ all three quantities are
positive whenever $c_s^2>0$, so the effective fluid is well behaved. For $\alpha<0$, $d\pt/dp>0$ requires
$\alpha>-1/(6p+2\epsilon c_s^{-2})$ \cite{Akarsu2018}.

\section{Two-fluid equilibrium equations}
\label{app:tov}
For the static metric, the nonzero components of the Einstein tensor are
\begin{align}
G^t_{\ t}&=-\frac{1}{r^2}\frac{d}{dr}\left[r\left(1-e^{-\lambda}\right)\right],\\
G^r_{\ r}&=e^{-\lambda}\left(\frac{\nu'}{r}+\frac{1}{r^2}\right)-\frac{1}{r^2}.
\end{align}
With $\tilde T^{(X)t}{}_t=-\et_X$ and $\tilde T^{(X)r}{}_r=\pt_X$, the $tt$ equation gives
$d[r(1-e^{-\lambda})]/dr=8\pi r^2\sum_X\et_X$. Defining $e^{-\lambda}=1-2m/r$ leads to Eq.~\eqref{eq:tov_m}.
The $rr$ equation gives Eq.~\eqref{eq:tov_nu}. The radial component of $\nabla_\mu\tilde T^{(X)\mu}{}_r=0$ is
\begin{equation}
\frac{d\pt_X}{dr}=-\left(\et_X+\pt_X\right)\frac{\nu'}{2}.
\label{eq:B3}
\end{equation}
Since $\pt_X$ depends on $r$ only through $p_X$, we have $d\pt_X/dr=(d\pt_X/dp_X)(dp_X/dr)$. Using
$\et_X+\pt_X=(\epsilon_X+p_X)[1+2\alpha(\epsilon_X+3p_X)]$ and $d\pt_X/dp_X$ from Appendix~\ref{app:theta} gives
Eq.~\eqref{eq:tov_p}. To compare with Ref.~\cite{Akarsu2018}, note that
\begin{equation}
\begin{split}
m+4\pi r^3\pt=m\biggl[1&+\frac{4\pi r^3p}{m}\\
&+\alpha\frac{4\pi r^3\epsilon^2}{m}\left(1+\frac{3p^2}{\epsilon^2}\right)\biggr]
\end{split}
\end{equation}
for one fluid, so Eq.~\eqref{eq:tov_p} agrees with the form given in Ref.~\cite{Akarsu2018}. The central boundary conditions are $m_X(0)=0$ and $\epsilon_X(0)=\epsilon_{c,X}$. The
metric function is fixed by $e^{\nu(R)}=1-2M/R$.

\section{Derivation of the radial pulsation equations}
\label{app:radial}
We perturb the metric as $\nu\to\nu+\delta\nu(t,r)$, $\lambda\to\lambda+\delta\lambda(t,r)$ and displace each fluid
by $\xi_X(t,r)$, so that $u_X^r=e^{-\nu/2}\partial_t\xi_X$ to first order. Since the equations are those of two
effective perfect fluids in GR, we follow the single-fluid derivation of Chandrasekhar \cite{Chandrasekhar1964},
keeping a sum over fluids wherever the metric perturbation is sourced.

The $tr$ component of the field equations gives $\partial_t\delta\lambda/r=8\pi\sum_X\tilde T^{(X)}_{tr}$,
with $\tilde T^{(X)}_{tr}=-a_Xe^{\lambda}\partial_t\xi_X$ and $a_X=\et_X+\pt_X$. Integrating in time,
\begin{equation}
\delta\lambda=-8\pi re^{\lambda}\sum_Xa_X\xi_X .
\label{eq:C1}
\end{equation}
For one fluid, $\lambda'+\nu'=8\pi re^{\lambda}a$ gives the familiar $\delta\lambda=-(\lambda'+\nu')\xi$.

Perturbing the $rr$ component, $\nu'=(e^{\lambda}-1)/r+8\pi re^{\lambda}\pt$, gives
\begin{equation}
\delta\nu'=\left(\nu'+\frac1r\right)\delta\lambda+8\pi re^{\lambda}\sum_X\delta\pt_X .
\label{eq:C2}
\end{equation}

The continuity equation~\eqref{eq:ncons}, together with $\sqrt{-g}\,u^t=r^2e^{\lambda/2}(1+\delta\lambda/2)$,
gives the Lagrangian change of $\nt_X$,
\begin{equation}
\frac{\Delta\nt_X}{\nt_X}=-\frac{e^{-\lambda/2}}{r^2}\partial_r\left(r^2e^{\lambda/2}\xi_X\right)-\frac{\delta\lambda}{2}.
\end{equation}
Using $\Delta\pt_X=\Gt_X\pt_X\Delta\nt_X/\nt_X$ [Eq.~\eqref{eq:Gamma}] and Eq.~\eqref{eq:C1},
\begin{equation}
\xi_X'=-\frac{\Delta\pt_X}{\Gt_X\pt_X}-\left(\frac{2}{r}+\frac{\lambda'}{2}\right)\xi_X+4\pi re^{\lambda}\sum_Ya_Y\xi_Y .
\label{eq:C3}
\end{equation}
With $\xi_X=r\zeta_X$ this is Eq.~\eqref{eq:puls1}.

The dynamics of each fluid follow from its Euler equation. To first order the radial component of $\nabla_\mu\tilde T^{(X)\mu}{}_r=0$ is
\begin{equation}
a_Xe^{\lambda-\nu}\partial_t^2\xi_X=-\delta\pt_X'-\left(\delta\et_X+\delta\pt_X\right)\frac{\nu'}{2}
-a_X\frac{\delta\nu'}{2}.
\label{eq:C4}
\end{equation}
The terms containing $\delta\lambda$ cancel, as in the background, and products of first-order quantities are
dropped. We now write Eulerian perturbations in terms of Lagrangian ones,
$\delta\pt_X=\Delta\pt_X-\pt_X'\xi_X$ and $\delta\et_X=\Delta\pt_X/\tilde c_{s,X}^2-\et_X'\xi_X$, and use
Eq.~\eqref{eq:B3} for $\pt_X'$ and its derivative. With $\partial_t^2\to-\omega^2$ this gives
\begin{align}
\Delta\pt_X'=&\;\omega^2a_Xe^{\lambda-\nu}\xi_X-\frac{\nu'}{2}\left(\frac{\Delta\pt_X}{\tilde c_{s,X}^2}
+\Delta\pt_X\right)\nonumber\\
&-\frac{a_X}{2}\left[\nu''\xi_X+\nu'\xi_X'+\delta\nu'\right].
\end{align}
Substituting Eq.~\eqref{eq:C3} for $\xi_X'$, the terms proportional to $\Delta\pt_X/\tilde c_{s,X}^2$ cancel exactly, because
$\Gt_X\pt_X=a_X\tilde c_{s,X}^2$. This cancellation removes the singular coefficient $1/\ct^2$ from the Euler equation and
is important for numerical stability near the surfaces. Using Eqs.~\eqref{eq:C1}--\eqref{eq:C2},
\begin{equation}
\begin{split}
\nu'\,4\pi re^{\lambda}\sum_Ya_Y\xi_Y+\delta\nu'={}&8\pi re^{\lambda}\sum_Y\Delta\pt_Y\\
&-8\pi e^{\lambda}\sum_Ya_Y\xi_Y .
\end{split}
\end{equation}

The second derivative $\nu''$ is removed with the $\theta\theta$ component of the background field equations,
\begin{equation}
e^{-\lambda}\left[\frac{\nu''}{2}+\frac{\nu'^2}{4}-\frac{\lambda'\nu'}{4}+\frac{\nu'-\lambda'}{2r}\right]=8\pi\pt ,
\end{equation}
gives $\nu''-\nu'(2/r+\lambda'/2)=16\pi\pt e^{\lambda}-\nu'^2/2-(3\nu'-\lambda')/r$. Collecting all terms and
writing $\xi_X=r\zeta_X$ gives Eq.~\eqref{eq:puls2}.

Two checks confirm the result. For one fluid, $4\pi re^{\lambda}a=(\lambda'+\nu')/2$ and $p'=-a\nu'/2$ reduce
Eq.~\eqref{eq:puls2} to
$\Delta p'=\zeta[\omega^2e^{\lambda-\nu}ar-4p'+p'^2r/a-8\pi e^{\lambda}apr]+\Delta p[p'/a-4\pi are^{\lambda}]$,
which is the single-fluid equation of Ref.~\cite{Kokkotas2001}. Near the centre, regularity of $\zeta_X'$ requires
Eq.~\eqref{eq:bc0}. At $r=R_X$, $\Gt_X\pt_X\to0$; a regular eigenfunction requires Eq.~\eqref{eq:bcR}.

\section{Zero-frequency mode and the critical curve}
\label{app:crit}
For $\omega=0$, Eqs.~\eqref{eq:puls1}--\eqref{eq:puls2} are the linearization of the equilibrium equations around a
given star, with the perturbation of each fluid generated by a Lagrangian displacement. By
Eq.~\eqref{eq:ncons}, such a displacement leaves $\Nt_X$ unchanged. Conversely, consider two neighbouring
equilibria with central densities $\epsilon_{c,X}$ and $\epsilon_{c,X}+\delta\epsilon_{c,X}$. If
$\delta\Nt_\NM=\delta\Nt_\DM=0$, the difference between them can be written as a displacement of each fluid that
is regular at the centre and has $\Delta\pt_X=0$ at each surface, i.e., as a solution of the pulsation equations
with $\omega=0$. A nontrivial $(\delta\epsilon_{c,\NM},\delta\epsilon_{c,\DM})$ with
$\delta\Nt_\NM=\delta\Nt_\DM=0$ exists if and only if the Jacobian determinant~\eqref{eq:critical} vanishes. Because
the eigenvalues depend continuously on the central densities, $\omega_0^2$ changes sign only on this curve, and
the region that contains dilute stars is stable. This argument is the one used for GR in
Refs.~\cite{Henriques1990,Zhou2025}; the only change in EMSG is that the conserved charges are $\Nt_X$.
The physical numbers $N_X$ are not conserved by the dynamics [Eq.~\eqref{eq:nnoncons}], so their Jacobian has
no relation to the spectrum. Fig.~\ref{fig:Neff} confirms this numerically.

% ==========================================================================================
\section{Likelihood approximations and emulator accuracy}
\label{app:like}
For a bivariate Gaussian with covariance $\mathsf{S}$, the region $\bm x^{\rm T}\mathsf{S}^{-1}\bm x\le k^2$ contains a
fraction $1-e^{-k^2/2}$ of the probability, so the $90\%$ region has $k^2=-2\ln0.1=4.61$. A uniform distribution inside
this ellipse has covariance $(k^2/4)\mathsf{S}$. For each NICER source we therefore compute the centroid $\bm\mu$ and the
covariance $\mathsf{C}$ of the area enclosed by the published $90\%$ contour, using Green's theorem for the polygon, and
set $\mathsf{S}=4\mathsf{C}/k^2$. In $(R/\mathrm{km},M/\Msun)$ this gives $\bm\mu=(12.81,1.333)$, standard deviations
$(1.39,0.18)$ and correlation $0.67$ for PSR J0030+0451; $\bm\mu=(12.65,2.073)$, $(1.12,0.066)$ and $0.26$ for PSR
J0740+6620 in the Amsterdam analysis; and $\bm\mu=(14.26,2.064)$, $(1.98,0.097)$ and $0.21$ for PSR J0740+6620 in the
Illinois-Maryland analysis. The dashed ellipses in Fig.~\ref{fig:postMR} show that the approximation reproduces the
size and orientation of the credible regions but not their skewness; a kernel density estimate of the published
posterior samples would capture it and is a natural refinement. For PSR J0437$-$4715 the likelihood is the product of a Gaussian in $M$ and a two-piece
Gaussian in $R$ with the quoted $68\%$ widths.

The posterior of $\tilde\Lambda$ from GW170817 is approximated by a log-normal distribution with median $300$ and
$\sigma_{\ln\tilde\Lambda}=\ln(800/110)/(2\times1.645)=0.60$, which reproduces the symmetric $90\%$ interval of
Ref.~\cite{Abbott2019PRX}. Reference~\cite{Abbott2019PRX} quotes this interval for a flat prior in $\tilde\Lambda$, so the log-normal
approximates the likelihood of $\tilde\Lambda$ and no prior has to be divided out. The posterior of $q$ is approximated
as flat on $[0.73,1]$, the $90\%$ range of the low-spin analysis. Because the original analysis used a prior uniform in
the component masses, the Jacobian of the change of variables from $(m_1,m_2)$ to $(\mathcal M,q)$ cancels, and only
the mass prior of our model, $(M_{\rm on}-M_{\rm lo})^{-2}$, remains. At fixed chirp mass, $\tilde\Lambda$ changes by
less than $2\%$ over this range of $q$, so the correlation between $q$ and $\tilde\Lambda$ can be neglected.

We checked the evidence in two ways. Direct integration of the likelihood over a grid in $(\alpha,\fdm)$ reproduces
the nested sampling values of $\ln B$ to within $0.1$. Replacing the Gaussian for PSR J0740+6620 by a two-piece
Gaussian in $R$ with the quoted $68\%$ widths, which follows the skewness of the published posterior, changes $\ln B$ by
less than $0.3$, the bound on $\alpha$ by $0.1\times10^{-38}\,\cmerg$ and the median of $\fdm$ by $0.6$ percentage
points. The alternative mass prior of Sec.~\ref{sec:bayes_results}, uniform in $\log_{10}\rho_{c,\NM}$ on the stable
branch, was evaluated in the same way.

The emulator was tested at four points away from the grid nodes, $(\alpha/10^{-38}\,\cmerg,\fdm)=(2.5,5\%)$,
$(-0.5,1\%)$, $(6,9\%)$ and $(8.5,3\%)$, where we computed the sequences directly. The largest differences between
the emulated and the computed stable branches are $0.002\,\mathrm{km}$ in $R_{1.4}$, $0.1\%$ in $\Lambda_{1.4}$ and
$0.001\,\Msun$ in $M_{\rm on}$ for the cubic interpolation used in the analysis, and $0.007\,\mathrm{km}$, $0.3\%$
and $0.006\,\Msun$ for linear interpolation. Errors of the emulator are therefore negligible compared with the
observational uncertainties.

Each run of dynesty uses $1000$ live points, uniform sampling within multiple bounding ellipsoids and the stopping
criterion $\Delta\ln Z<0.05$. A run takes $10$ to $20\,\mathrm{s}$ and yields about $2500$ posterior samples. The GR
model without DM has no free parameter, so its evidence is simply the likelihood at $\alpha=\fdm=0$. With the causal prior the likelihood is set to
zero for $\alpha<\alpha_c(\fdm)$, and the evidence returned by the sampler is divided by the allowed fraction of the
prior volume, $0.92$ for EMSG with DM and $0.93$ for EMSG without DM. Repeating the
analysis of the full data set with $400$ live points and the narrower prior $\alpha\le5\times10^{-38}\,\cmerg$ gives the
same posterior within sampling noise.

% ==========================================================================================

\renewcommand{\emph}[1]{#1}
\bibliography{refs}

\end{document}